# Holistic Inverse Design of Metasurface-Integrated Light-Emitting Diodes Using a Differentiable Diffraction Matrix Method

*Jinwoo Song*[1,†], *Chanhyung Park*[1,2,†], *Jeong Min Shin*[1,2], *and Min Seok Jang*[1,*]

[1]School of Electrical Engineering, Korea Advanced Institute of Science and Technology (KAIST), Daejeon, 34141, Republic of Korea

[2]KAIST InnoCORE PICORE Center (Photonic artificial Intelligence COmputing REsearch Center), Korea Advanced Institute of Science and Technology (KAIST), Daejeon, 34141, Republic of Korea

[*]E-mail: jang.minseok@kaist.ac.kr

[†]J. Song and C. Park contributed equally to this work.

**Abstract:** Periodic corrugations in light-emitting diodes (LEDs) extract trapped light and shape its angular distribution. The emission depends on both the corrugation and the layer stack, but the two are usually designed sequentially because of the high computational cost. Here, a differentiable diffraction matrix method provides the gradient of angle-resolved light extraction efficiency with respect to all design parameters and thus enables holistic design, in which the corrugation and the layer stack are optimized together. Computing this gradient in two stages over groups of diffraction-coupled wavevectors keeps the memory of each parallel worker small. A small fictitious absorption added to the organic layers during optimization stabilizes convergence. A model organic LED optimized for forward emission extracts 16% more light within 15° of the normal than an optimized planar device. A second device, designed for directional emission with a one-dimensional freeform metasurface (metagrating), sends 19.0% of the light to the target side and 6.6% to the opposite side, mainly by extracting trapped light. Furthermore, holistic design outperforms a sequential design for 10 of 11 initial gratings. Treating the metasurface and layers as one system thus opens a practical route to LEDs with tailored emission.

**Keywords:** automatic differentiation, diffraction matrix method, directional emission, inverse design, light extraction, light-emitting diodes, metasurfaces

# 1. Introduction

Displays increasingly require light-emitting diodes (LEDs) that emit in chosen directions, for example, to increase the on-axis luminance or to restrict the viewing zone to one side in privacy and automotive displays.[1,2] In organic LEDs (OLEDs) and micro-LEDs (µLEDs), the leading technologies for high-resolution displays,[3,4] however, much of the light generated inside never leaves the device, because it is trapped in waveguide modes of the high-index layers or lost to surface plasmon polariton (SPP) modes at the metal electrodes.[5] Wavelength-scale periodic corrugations diffract this trapped light into free space,[6–9] and they therefore affect both the light extraction efficiency (LEE) and the emission directions. Metasurfaces, including metagratings with several subwavelength features in each period, allow finer control and can direct the emission to one side.[10–12]

The emission of such a device depends on both the corrugation and the layer stack, and the two should therefore be designed together. The electrodes of a thin-film LED form a microcavity, and the layer thicknesses determine which waveguide modes exist and how much of the light is emitted into each of them.[5] The corrugation then diffracts each mode into a direction that depends on both its period and the effective index of the mode, which is set by the layers. Accordingly, the light extraction of corrugated LEDs depends on both the layer thicknesses[13] and the coherent coupling between cavity and scattered modes.[14] We refer to the simultaneous optimization of the corrugation and the layer stack as holistic design.

In practice, however, the two are usually designed sequentially. The layer stack is first optimized or chosen for the emission of a planar device,[14–17] and a few parameters of the corrugation are then varied on this fixed stack.[6,7,17] The main reason is the computational cost. The emission of an LED comes from a large number of independent dipoles with different positions and orientations, and a full-wave simulation, such as a finite-difference time-domain (FDTD) simulation,[18] has to be repeated for many of them, so that calculating the LEE of a single structure takes hours to days.[19] Global search methods such as genetic algorithms, particle swarm optimization, and Bayesian optimization compare the LEE of many candidate structures, and the number of candidates they need grows quickly with the number of design parameters.[20,21] Such searches have therefore been limited to a small number of parameters of the corrugation[12,22] or to the arrangement of scatterers on a small pixel.[23]

To reduce this cost, we previously developed the diffraction matrix method (DMM), which calculates the LEE of a corrugated LED $10^2$–$10^4$ times faster than FDTD with comparable accuracy.[19] The DMM decomposes the three-dimensional emission of the dipoles into plane waves with different in-plane wavevectors, so that it gives the full angular distribution of the emission as well as the LEE. It describes the diffraction of these waves at the corrugation by matrices obtained from rigorous coupled-wave analysis (RCWA) and averages over all dipoles analytically. However, these matrices have to be calculated again whenever the shape of the corrugation changes, which takes minutes per structure[19] and hinders a global search over thousands of structures.

A gradient-based local optimization can reduce the required number of evaluations to a few tens to hundreds.[21,24,25] In full-wave simulations, however, the LEE and its gradient generally have to be calculated for many dipoles in every evaluation. Previous gradient-based designs of LEDs have therefore relied mostly on two-dimensional simulations,[26–29] which cannot describe how a real dipole emits in all three dimensions. A three-dimensional optimization of both the metasurface and the layer thicknesses has been reported for a micrometer-sized μLED pixel enclosed by metal walls,[30] but only the total LEE was optimized, not the emission direction.

Automatic differentiation (AD) offers a way to obtain the gradient with respect to all design parameters directly from the DMM at the cost of a few forward calculations.[31,32] AD has been combined with RCWA to design meta-optics, color routers,[33–35] and the μLED pixel described above.[30] Because the DMM is also based on RCWA and already includes the average over all dipoles, AD can in principle give the gradient of the directional LEE without simulating each dipole. However, two difficulties arise in a thin-film LED, where the trapped light travels over many periods of the corrugation and forms sharp resonances. First, the emission has to be calculated at many closely spaced wavevectors, and AD has to store the intermediate results for all of them, which requires a large amount of memory. Second, the LEE can change abruptly with a small change in the structure, which makes the optimization unstable.

In this work, we develop a differentiable DMM that overcomes these two difficulties and use it for the holistic design of directional LEDs. We divide the wavevectors into groups coupled by diffraction and compute the gradient in two stages, so that each parallel worker stores the intermediate results of only one group. We also add a small fictitious absorption to the organic layers during the optimization, which broadens the resonances and stabilizes convergence, and evaluate all final designs without it. We then apply the method to two model OLEDs. The first, optimized for forward emission, diffracts a waveguide mode toward the surface normal, and its forward emission stays high over a broader wavelength range than that of an optimized planar device. The second contains a one-dimensional freeform metagrating with several pillars per period, whose widths and positions are optimized individually, and sends about three times as much light to the target side as to the opposite side. Furthermore, holistic design of this device outperforms the sequential procedure for 10 of 11 initial gratings. These results suggest that the metasurface and the layer stack of a directional LED should be designed as one optical system.

# 2. Differentiable Diffraction Matrix Method

## 2.1. Forward Model and Automatic Differentiation

The DMM is a semi-analytical optical simulation method for light propagation, mode conversion, and diffraction in periodically corrugated LEDs.[19] As an extension of the transfer matrix method (TMM) to reciprocal space, the DMM decomposes light emission at the active layer into plane waves and tracks the complex amplitude of each diffracted plane wave defined by its in-plane wavevector. When a one-dimensional periodic corrugation with a period $P$ is present along the $x$-direction, the in-plane wavevector of an incident wave is no longer conserved but follows the diffraction relation:

$$k_{x,m} = k_x + mG \tag{1}$$

where $k_x$ is the $x$-component of the incident wavevector, $k_{x,m}$ is the $x$-component of the $m$-th order diffracted wave, and $G = 2\pi/P$ is the magnitude of the grating vector. The complex amplitudes of the plane waves coupled by this relation are collected in a state vector with $N = 2M + 1$ entries per polarization, where $M$ is the highest diffraction order considered. To account for polarization conversion in conical diffraction, the state vector contains both transverse electric (TE) and transverse magnetic (TM) components, and each diffraction matrix $\mathbf{R}$ consists of the four blocks TE→TE, TM→TE, TE→TM, and TM→TM.

The reflection and transmission diffraction matrices of the corrugated interfaces are calculated with RCWA,[36,37] and wave propagation through the uniform layers is described by diagonal propagation matrices. We use a scattering-matrix RCWA[38] based on meent[34] that solves many incidence angles in a single batched calculation; the Fourier convolution matrices of the grating are built once and shared by all angles in the batch.

The LEE is defined as LEE = $F_{out}/F$, where $F$ is the total power emitted by the dipole and $F_{out}$ is the power radiated into free space. Both are obtained by integrating power densities over the normalized in-plane wavevector $\mathbf{u} = \mathbf{k}/(n_{org}k_0)$, where $n_{org}$ is the refractive index of the organic layer. The power dissipation density $K(\mathbf{u})$,[39–41] which gives $F$, follows from the field at the dipole position, including the waves reflected from the top and bottom interfaces; the multiple reflections between the interfaces are summed analytically by scattering-matrix algebra (Section S1, Supporting Information). Because the diffraction matrices do not depend on the dipole orientation and the dipole position enters only through a phase factor, the average over dipole positions and orientations needs no additional calculation.[19] The outcoupled power density is obtained from the amplitude vector $\mathbf{A}_{top}$ of the waves that reach the top interface:

$$\boldsymbol{A}_{out} = \boldsymbol{T}_{+}\boldsymbol{A}_{top}, \;\; K_{out}(\boldsymbol{u}) = \frac{1}{2} c\epsilon_0 |\boldsymbol{A}_{out}(\boldsymbol{u})|^2 \mathrm{Re}(\cos\theta_{air}) \tag{2}$$

where $\mathbf{T}_{+}$ is the transmission diffraction matrix of the top interface, $\mathbf{A}_{out}$ is the amplitude vector of the waves transmitted into air, $\mathbf{A}_{out}(\mathbf{u})$ denotes its two components, TE and TM, for the wave that leaves the device at $\mathbf{u}$, and $\theta_{\mathrm{air}}$ is its emission angle in air. For a flat top interface, $\mathbf{T}_{+}$ is diagonal, and the expression reduces to that of the original DMM.[19] Integrating $K(\mathbf{u})$ and $K_{out}(\mathbf{u})$ over $\mathbf{u}$ gives $F$ and $F_{out}$. Even with the original DMM, gradient-free design over many continuous parameters requires many RCWA calls,[20] and RCWA takes about 95% of the original DMM forward time.[19] Gradient-based optimization reduces the number of calls, provided that the gradient of LEE with respect to all parameters can be computed at the cost of a few forward calculations. To obtain this gradient, we implement the DMM in an AD framework, PyTorch.[32,42] Let $\mathbf{x} = [x_1, x_2, \ldots]^{\mathrm{T}}$ denote the design parameters of the device (**Figure 1**). Every operation in the LEE calculation, from the Fourier expansion of the grating permittivity and the RCWA eigenvalue problem to the matrix inversions in the scattering-matrix algebra, is differentiable.[33] Reverse-mode AD therefore propagates the derivative of LEE from the output back through these operations by the chain rule and gives the gradient $\nabla_{\mathbf{x}}\mathrm{LEE}$ with respect to all parameters in one backward pass. The backward pass through the eigendecomposition in RCWA contains factors $1/(\lambda_j - \lambda_i)^*$, which diverge when two eigenvalues are degenerate or nearly degenerate, for example at band crossings. We regularize these factors by Lorentzian broadening,[43] replacing $1/\Delta\lambda_{ij}^*$ with $\Delta\lambda_{ij}/(|\Delta\lambda_{ij}|^2 + \delta)$, where $\Delta\lambda_{ij} = \lambda_j - \lambda_i$ and $\delta = 10^{-10}$. This keeps the gradient finite while leaving it unchanged for well-separated eigenvalues.

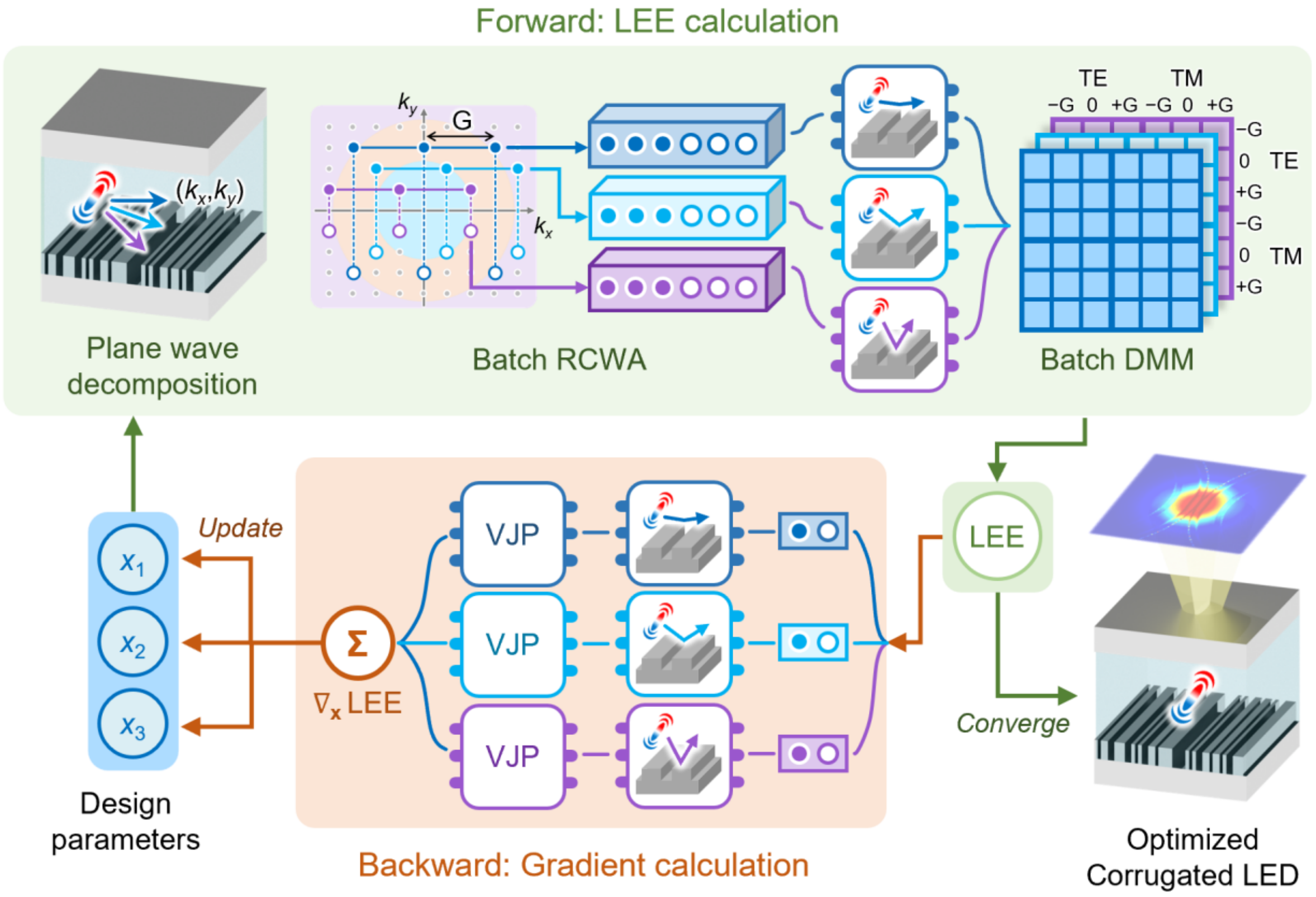

**Figure 1. Differentiable DMM framework for gradient-based design of periodically corrugated LEDs.** Top (green), forward pass: the dipole emission is decomposed into plane waves ($k_x$, $k_y$), which are grouped into Bloch groups (filled circles, spaced by $G$) and their mirror images across the $k_x$ axis (symmetry groups, open circles); each color marks one batch, and batch RCWA and batch DMM compute the light extraction efficiency (LEE). Bottom (orange), backward pass: each batch is re-solved in parallel with automatic differentiation and mapped via a vector–Jacobian product (VJP) onto the design parameters $x_1$–$x_3$ (layer thicknesses, grating period, and duty cycles), then summed (Σ) into $\nabla_{\mathbf{x}}$LEE to update the structure until convergence (bottom right; far-field pattern illustrative).

## 2.2. Bloch-Group Decomposition and Two-Stage Gradient Calculation

Recording the entire forward calculation as one computational graph, the most direct way to obtain $\nabla_{\mathbf{x}}$LEE, needs memory that grows with the number of sampled wavevectors. For the DMM, such a graph keeps the intermediate tensors of every RCWA eigendecomposition and scattering-matrix operation in memory until the backward pass is finished, and the emission of an incoherent dipole ensemble is decomposed into many plane waves. This limits both the sampling density and the number of calculations that can run in parallel.

The structure of the LEE allows the gradient to be computed in independent parts. Because the dipoles emit incoherently, the outcoupled power $F_{out}$ and the total emitted power $F$ are incoherent sums over the sampled wavevectors $\mathbf{u}_i$:

$$F_{out} = \sum_i F'_{out}(\boldsymbol{u}_i), \;\; F = \sum_i F'(\boldsymbol{u}_i) \tag{3}$$

where $F'_{out}(\boldsymbol{u}_i)$ and $F'(\boldsymbol{u}_i)$ are the outcoupled and emitted power of the plane wave with the normalized in-plane wavevector $\mathbf{u}_i$. The gradient of LEE = $F_{out}/F$ is

$$\nabla_{\boldsymbol{x}} \mathrm{LEE} = \frac{(\nabla_{\boldsymbol{x}} F_{out})F - F_{out}(\nabla_{\boldsymbol{x}} F)}{F^2} \tag{4}$$

where $\nabla_{\mathbf{x}} F_{out}$ and $\nabla_{\mathbf{x}} F$ are, like the powers themselves, sums of the gradients of the partial powers over $\mathbf{u}_i$. The partial powers at $\mathbf{u}_i$ depend only on the plane waves that the grating couples to $\mathbf{u}_i$. Their gradients can therefore be computed separately for sets of coupled wavevectors and accumulated, without building a single graph for the whole wavevector space.

We partition the sampled wavevectors into Bloch groups, which share one RCWA eigenvalue problem, and symmetry groups, which are related by mirror symmetry (Figure 1, upper panel). A Bloch group contains wavevectors with the same $k_y$ whose $k_x$ differ by integer multiples of $G$. By Equation (1), these waves excite the same set of diffracted harmonics and share one RCWA eigenvalue problem, so a single batched RCWA calculation gives the diffraction matrices of the whole Bloch group. A symmetry group contains wavevectors related by the mirror symmetry of the structure. For a one-dimensional grating along $x$, the waves at $(k_x, k_y)$ and $(k_x, -k_y)$ see identical boundary conditions, and so do $(\pm k_x, \pm k_y)$ when the grating profile is also mirror-symmetric in $x$. The diffraction matrices of the mirror partners are then obtained by a coordinate transformation without solving RCWA again. Here “group” refers to a set of wavevectors, not to a point group in the group-theoretical sense.

Each Bloch group, together with its mirror partners, defines an independent task (batch), and we compute the gradient in two stages (Figure 1, lower panel). The first stage finds how the LEE depends on the diffraction matrices, and the second finds how the diffraction matrices depend on the structure. In the first stage, the RCWA of each task is solved without recording a computational graph. The DMM post-processing of the task is then differentiated to give the derivative (cotangent) of LEE with respect to the RCWA outputs of that task, that is, the reflection and transmission diffraction matrices. Because the tasks are coupled only through the two sums $F_{out}$ and $F$, the cotangents of all tasks are completed once these sums are known. Parameters that enter only the post-processing, such as the emitter position and the thicknesses of layers outside the RCWA calculation, are fully differentiated in this stage. In the second stage, the RCWA of each task is solved again with the graph recorded, and the vector–Jacobian product with the stored cotangent gives the contribution of the task to the gradient through RCWA. This contribution covers the parameters of the layers solved by RCWA, namely the period, the grating height, the duty cycles, and the thicknesses of any uniform layers solved together with the grating. The period also affects the post-processing, and this part of its gradient is obtained in the first stage. Summing these contributions over all tasks and adding the first-stage gradients gives $\nabla_{\mathbf{x}}\mathrm{LEE}$.

Because only the graph of one task is held in memory at a time, the graph memory of each worker is set by a single task, and many workers can run in parallel. This scheme solves RCWA twice for every task, similar to recomputation (checkpointing) strategies in reverse-mode AD.[44] The resulting memory and calculation times are compared with those of the original DMM in Section 3.1.

## 2.3. Design Parameterization and Lossy Optimization

The design variables $\mathbf{x}$ consist of the thicknesses of the organic layers, the grating period $P$, the grating height $t$, and a duty-cycle vector $\mathbf{D} = [D_1, \ldots, D_{NC}]$ that describes several pillars within one period. This representation allows the grating profile within a period to change shape during optimization rather than being fixed to a single rectangular pillar. To keep the structures fabricable, we require the width of each pillar and of each gap to be either zero or at least 0.2 times the grating height, that is, a height-to-width ratio of at most 5. For the directional design, each of the $N_p$ pillars in a period is described by two duty-cycle values that set its left and right edges, so that $N_C = 2N_p$, and the constraint is enforced by a penalty term from the first iteration and by a projection of $\mathbf{D}$ onto the feasible set from the 11th iteration onward. The number of pillars used for each design is given in Section 3.

We use two figures of merit (FoMs), one for forward and one for directional emission, and update all variables with the Adam optimizer[45] (Section S11). For forward emission, the FoM is the LEE within 15° of the surface normal ($\mathrm{LEE}_{15°}$). For directional emission, the FoM rewards the LEE into a target angular range and penalizes the LEE into an undesired range:

$$\mathrm{FoM} = \mathrm{LEE}_{target} - w\,\mathrm{LEE}_{undesired} \tag{5}$$

where the weight $w$ increases linearly from 0.1 to 1.3 over the optimization. Starting with a small $w$ lets the optimizer first raise $\mathrm{LEE}_{\mathrm{target}}$ before the penalty on $\mathrm{LEE}_{\mathrm{undesired}}$ becomes dominant. The FoM values in Section 3.4 are calculated with the final weight, $w = 1.3$.

During optimization, we add a small fictitious absorption to the organic layers, $\varepsilon_{\text{org}} + i \cdot \text{Im}\{\varepsilon\}$, and keep a lossless region on both sides of the emitter so that the emission itself is not absorbed. For all optimized grating structures (Sections 3.2–3.4), $\text{Im}\{\varepsilon\} = 0.02$ and the lossless region is 60 nm thick on each side of the emitter. We refer to this 120-nm region as the emission zone; it differs from the surrounding organic layers only by the absence of absorption during the optimization, and the dipoles lie in a single plane at its center (see below). The absorption broadens the sharp waveguide and SPP resonances, which would otherwise make gradient-based updates unreliable, and smooths the LEE–period landscape (Section 3.2).[29,46,47] After optimization, every design is evaluated again with lossless organic layers, and all LEE values reported in Section 3 are lossless unless stated otherwise.

The emitters are modeled as dipoles with equal weights for the $x$, $y$, and $z$ orientations, located in a plane at the center of the emission zone and averaged over the lateral position within one period. The refractive indices of Ag, Al, and GaP are taken from the literature.[48–50] Each optimization is performed at a single wavelength. The highest diffraction order $M$ and the resolution, defined as the number of sampled wavevectors per grating vector $G$ along each axis, are given in the figure captions.

# 3. Results and Discussion

## 3.1. Accuracy, Speed, and Memory of the Differentiable DMM

We first compare the differentiable DMM with the original DMM of Park et al.[19] and with FDTD. The far-field comparison uses the structure in **Figure 2a**. The timing and memory comparisons use the structure of Park et al. ($P$ = 340 nm, $n_{org}$ = 1.8, $\lambda$ = 520 nm) so that they can be compared with the reported times; these calculations are for planar emission, that is, emission from a plane of incoherent, isotropic dipoles averaged over their lateral position,[19] rather than from a single dipole.

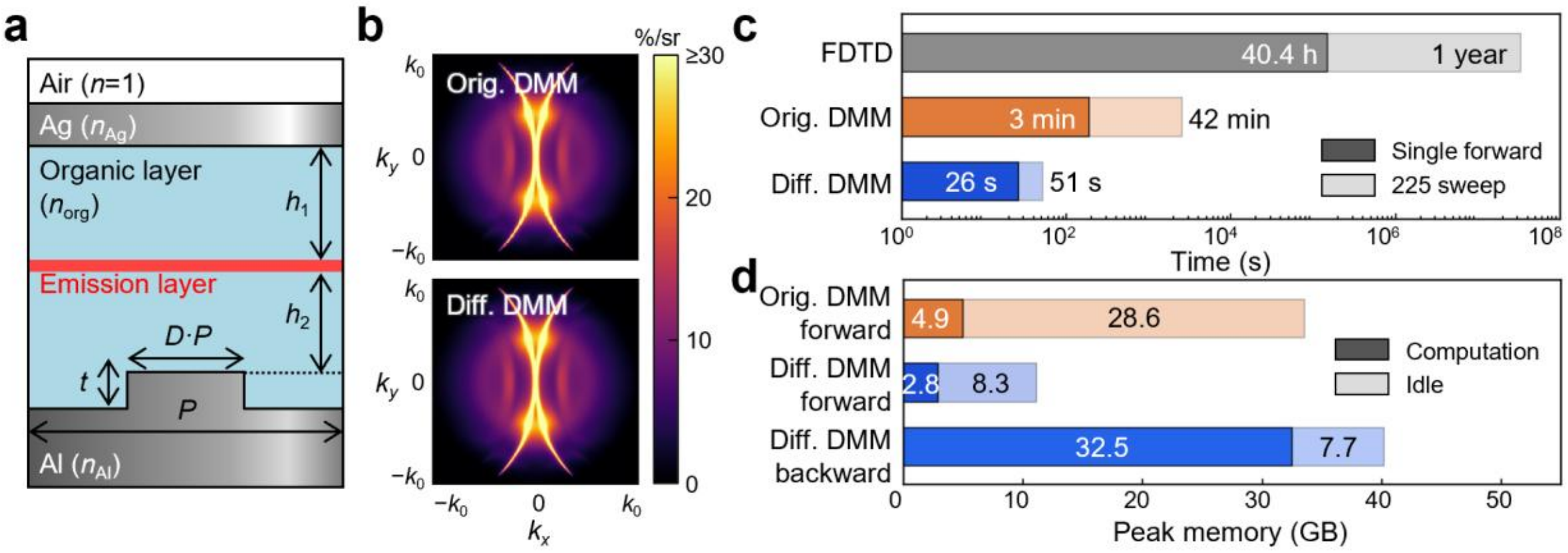

**Figure 2. Accuracy, speed, and memory of the differentiable DMM compared with FDTD and the original DMM.** (a) Structure used for the far-field comparison in (b): a 15 nm Ag layer, an organic layer with $n_{org}$ = 1.5, and an Al grating (period $P$ = 405 nm, duty cycle $D$ = 0.5, height $t$ = 50 nm) on an Al substrate; $h_1$ = 200 nm, $h_2$ = 100 nm, and $\lambda$ = 530 nm. (b) Far-field radiant intensity (%/sr) over the light cone computed by the original DMM (top) and the differentiable DMM (bottom) for planar emission ($M$ = 20, resolution 150); values above 30%/sr are saturated. (c) Wall-clock time of a single forward LEE evaluation (dark) and a 225-point parameter sweep (light); FDTD and original-DMM times are taken from Park et al.[19] (FDTD sweep scaled from 225 single runs). (d) Peak memory summed over all processes, split into idle and computation footprints; “backward” includes one forward pass plus the gradient with respect to all five design variables, and “forward” uses the forward-only path (Section S10). Timing and memory in (c) and (d) were obtained for the structure of Park et al. with 36 workers, the same number as the process pool of the original DMM, for planar emission with $M$ = 20 and resolution 40 on the same workstation (2 × Intel Xeon Gold 5220; Table S6).

The differentiable DMM reproduces the far field of the original DMM, and the LEE values of the two methods agree within 1% (Figure 2b). The two maps show the same features, including the vertical diffraction band produced by the grating and the ring near the edge of the light cone. Because the differentiable DMM reproduces the forward result of the original DMM, the agreement of the original DMM with FDTD within 2%[19] carries over to the differentiable DMM.

With 36 workers, as for the original DMM, a single forward LEE evaluation takes 26.1 s with the differentiable DMM, compared with 186 s with the original DMM and 40.4 h with FDTD, both reported by Park et al. on the same workstation[19] (Figure 2c). The differentiable DMM is thus 7.1 times faster than the original DMM and about 5,600 times faster than FDTD. Part of this speedup comes from solving RCWA for less than a quarter as many wavevectors, mainly because the mirror symmetry of the structure is used (Section 2.2). For gratings without mirror symmetry in $x$, such as the directional design in Section 3.4, only the symmetry in $k_y$ applies, and about twice as many wavevectors are solved. The two-stage scheme does not reduce the arithmetic itself; it enables the same parallel execution for the gradient by keeping the memory of each worker small.

A sweep over 225 combinations of organic-layer thickness and emitter position runs 50 times faster with the differentiable DMM than with the original DMM (Figure 2c). In both methods, the diffraction matrices do not change during the sweep, so only the DMM post-processing is repeated.[19]

The gradients of $\mathrm{LEE}_{15°}$ with respect to the duty cycle, the period, the grating height, and the organic-layer thickness agree with central finite differences to within a relative difference of $5 \times 10^{-9}$ for the structure of Park et al. (Table S1). With 36 workers, computing the gradient with respect to all parameters takes about three times as long as a forward evaluation (Table S6). In FDTD, a gradient requires at least one additional adjoint simulation, roughly doubling the cost of a forward run, whereas finite differences require one forward run per parameter in addition to the unperturbed one.[24]

With the two-stage scheme, dozens of workers fit on a single workstation for the gradient as well as for the forward calculation. Each worker needs at most 1.66 GB for the gradient with respect to the grating parameters and the organic thickness, whereas recording the same gradient in a single graph requires 213.9 GB in one process (Table S6). With 36 workers, the peak memory is about 40 GB when the gradient with respect to all design variables is included, compared with about 34 GB for the forward calculation alone with the original DMM and about 11 GB with the differentiable DMM, mainly because of a smaller idle footprint (Figure 2d, Section S10).

## 3.2. Lossy Organic Layers Stabilize Gradient-Based Optimization

With lossless organic layers, $\mathrm{LEE}_{15°}$ changes too sharply with the grating period for gradient-based optimization, which requires a figure of merit that varies smoothly with the design variables (**Figure 3a**). For the stack in the inset, $\mathrm{LEE}_{15°}$ oscillates sharply over most of the range $P$ = 300–500 nm, with its maximum at $P$ = 426 nm. The oscillations originate from the sharp waveguide and SPP resonances of the stack.[5,6] The waveguide resonance of the planar stack spans only $\Delta P = 0.62$ nm in period (Figure 3b), and $LEE_{15°}$ changes on average by 12.6% per 1-nm step in $P$. The regular fine ripple, in contrast, arises from sampling the sharp resonances on the discrete wavevector grid of the DMM and is a numerical rather than a physical feature (Section S3). On such a landscape, the gradient with respect to $P$ reflects the nearest resonance rather than the overall trend, and gradient-based updates make little consistent progress.

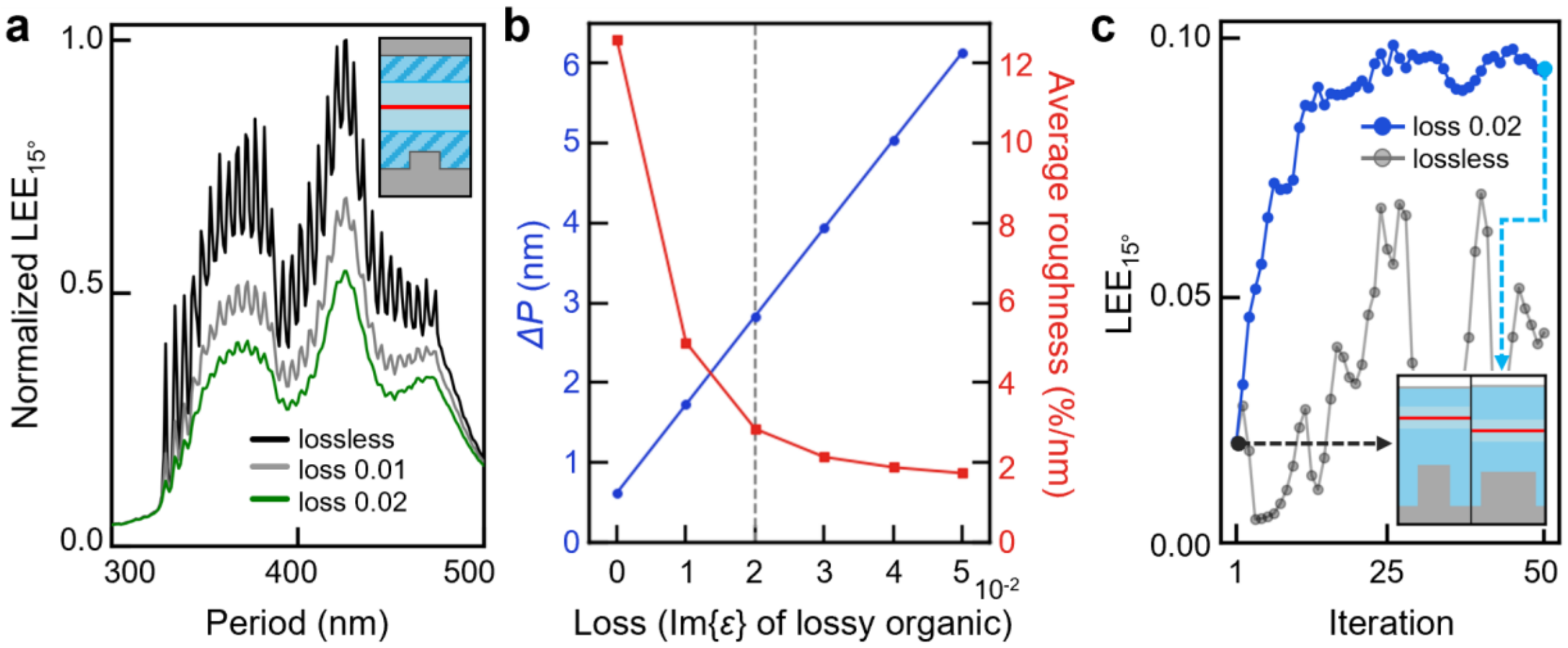

**Figure 3. Lossy organic layers stabilize gradient-based optimization of the grating period.** (a) $LEE_{15°}$ versus grating period $P$ for lossless and lossy stacks, normalized to the lossless peak at $P = 426$ nm. Inset: stack of (a) and (b) (Ag 12 nm / lossy organic 130 nm / emission zone (red line) / lossy organic 110 nm / Ag grating of height 50 nm, $D = 0.5$), with the layer sequence of (c). (b) Waveguide-resonance period width $\Delta P$ (blue; planar-stack FWHM at $P = 400$ nm) and roughness $\langle|\Delta LEE|\rangle/\langle LEE\rangle$ (red; 1-nm steps over $P = 300–500$ nm) versus $\mathrm{Im}\{\varepsilon\}$; dashed line, $\mathrm{Im}\{\varepsilon\} = 0.02$ used in (c). (a) and (b): resolution 80, $M = 10$. (c) $LEE_{15°}$ during optimization (resolution 80, $M = 10$) with $\mathrm{Im}\{\varepsilon\} = 0.02$ (blue) and without loss (gray) from the same initial structure; both curves are re-evaluated without loss at resolution 120 with $M = 10$; light-blue marker, iteration 50. Insets: initial (left; $P = 390$ nm, $D = 0.449$, organic 95.8 and 196.2 nm, height 221.6 nm) and final (right) cross-sections. All panels use $n_{org} = 1.5$ and $\lambda = 530$ nm; in the lossy stacks, $\mathrm{Im}\{\varepsilon\}$ is added only outside the 120-nm emission zone.

Adding absorption to the organic layers outside the emission zone (Section 2.3) broadens these resonances. As $\mathrm{Im}\{\varepsilon\}$ increases from 0 to 0.02, $\Delta P$ widens from 0.62 to 2.83 nm and the average change in $LEE_{15°}$ per 1-nm step falls from 12.6% to 2.8% (Figure 3b). The absorption suppresses both the sampling ripple and the sensitivity to individual resonances. This is analogous to averaging the local density of states over a Lorentzian frequency window,[46] which corresponds to the finite linewidth of a real emitter. Absorption also lowers $LEE_{15°}$, but the overall shape of the LEE–period curve, which guides the optimization, is preserved (Figure 3a). We use $\mathrm{Im}\{\varepsilon\} = 0.02$ because larger absorption smooths the landscape only slightly further, whereas $LEE_{15°}$ keeps decreasing (Section S3).

With the absorption, the optimization reaches a higher lossless $LEE_{15°}$ and keeps it, whereas without it $LEE_{15°}$ rises and falls (Figure 3c). Both runs start from the same structure with the same settings, and all values shown are $LEE_{15°}$ evaluated without loss. With $\mathrm{Im}\{\varepsilon\} = 0.02$ (blue), $LEE_{15°}$ rises to 0.0934 without large drops. Without loss (gray), the optimization reaches at most 0.0699, then drops sharply, and ends at 0.0431. This behavior is consistent with the landscape in Figure 3a: when $LEE_{15°}$ changes sharply across a resonance, a step that improves the figure of merit on one side can overshoot to the other. The same behavior appears when only the grating period of the device in Figure 3a,b is optimized (Figure S1).

## 3.3. Forward Emission of the $LEE_{15°}$-Optimized Device

We compare the corrugated device optimized for $LEE_{15°}$ in Section 3.2 (iteration 50 in Figure 3c) with a planar device optimized for the same figure of merit (**Figure 4**). In the corrugated device, the bottom Ag grating has a single rectangular pillar per period ($P = 396$ nm, $D = 0.725$, height 191 nm), and the emission zone lies between organic layers of 167 nm (below) and 166 nm (above). For the planar device, a lossless parametric sweep of the two organic-layer thicknesses gives the highest $LEE_{15°}$ at 530 nm for 180 nm below and 170 nm above the emission zone. Both devices are evaluated without loss. For single $x$-, $y$-, and $z$-oriented dipoles in the corrugated device, the far-field patterns calculated by the DMM agree well with FDTD (Figure S2a).

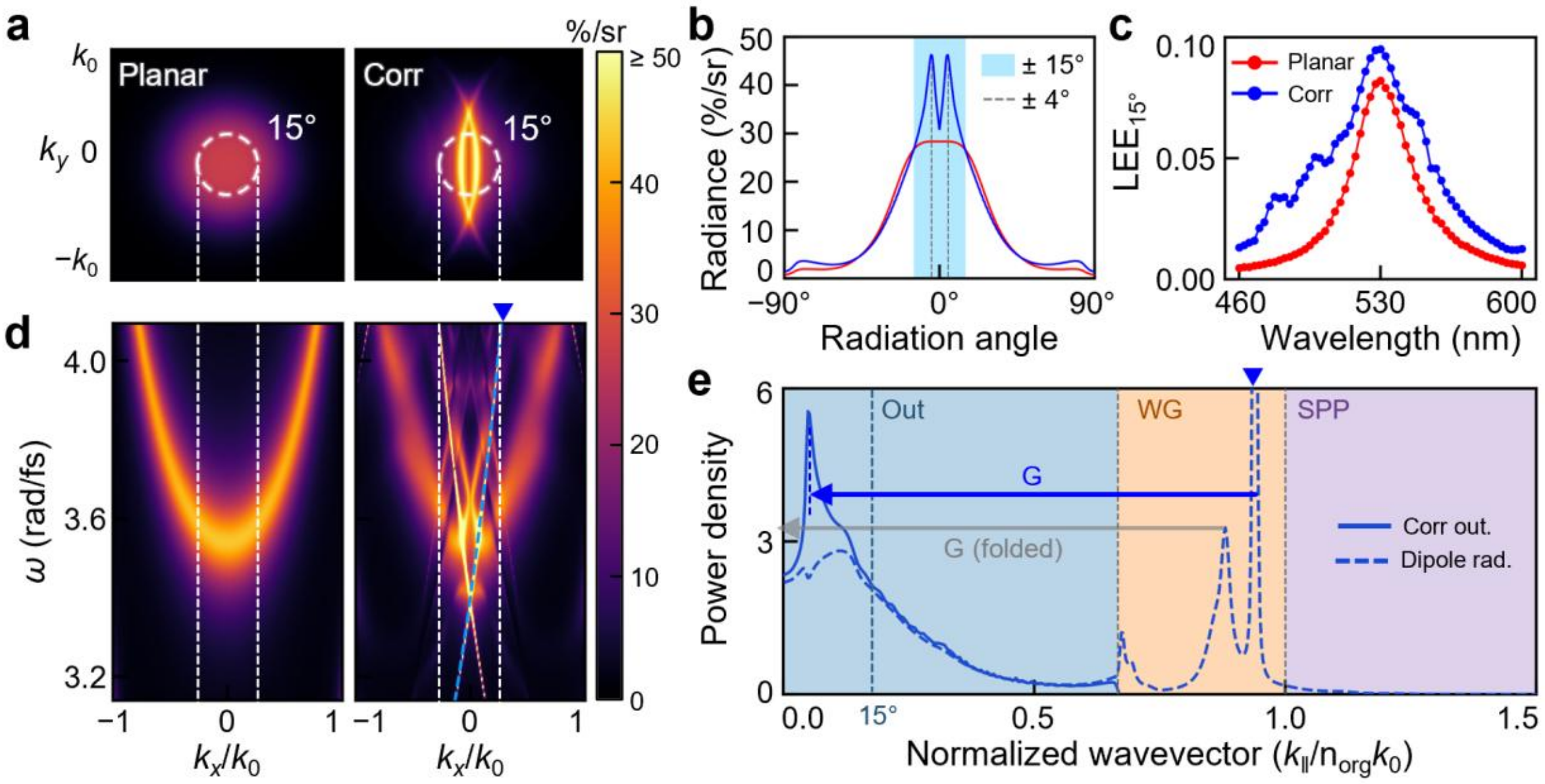

**Figure 4. Forward emission of the $LEE_{15°}$-optimized grating device compared with an optimized planar device.** (a) Far-field radiant intensity (%/sr) of the planar (left) and corrugated (right) devices, weighted by a Lorentzian spectrum (531 nm, FWHM 22 nm); dashed circles, $\theta$ = 15°; values above 50%/sr are saturated. (b) Azimuthally averaged radiance (%/sr) versus polar angle, with the $k_x < 0$ and $k_x > 0$ halves averaged separately and plotted at $-\theta$ and $+\theta$, with the same spectral weighting; shaded band, ±15°; dashed lines, ±4°. (c) $LEE_{15°}$ spectra. (d) Radiance along $k_y = 0$ versus $k_x/k_0$ and $\omega$ (460–600 nm), on the color scale of (a); white dashed lines, ±15°; light-blue dashed line, −1st-order diffraction of the TE waveguide mode ($n_{eff} = 1.407$; ▼, same mode as in (e)). (e) Azimuthally averaged power density of the corrugated device at $\lambda = 530$ nm versus $u$ (solid, outcoupled to air at the exit $u$; dashed, dipole emission at the emitted $u$); ▼, TE waveguide mode at $u = 0.938$. Arrows, grating-vector shifts ($\Delta u = 0.892$); G (folded) folds from negative $u$ to $|u|$. Resolution 150 with 0.5-nm steps in (a), (b), and (d); resolution 200 in (c) and (e), with 2.5-nm steps in (c); $n_{org} = 1.5$ and $M = 10$ throughout.

The corrugated device concentrates its emission in a narrow lens-shaped band along $k_y$, with peaks at ±4° (Figure 4a,b). Here, the radiant intensity is the emitted power per unit solid angle, and the radiance is the radiant intensity divided by $\cos \theta$; both are normalized to the total dipole power. The radiant intensity of the planar device is nearly uniform inside the 15° circle and decreases gradually outside it. In the corrugated device, two bright arcs form the edges of the band. Both radiance peaks lie within the 15° cone (Figure 4b), and, like the arcs, they arise from diffracted waveguide modes.

The corrugated device has a higher $LEE_{15°}$ than the planar device at every wavelength from 460 to 600 nm (Figure 4c). At 530 nm, where both devices reach their maximum, $LEE_{15°}$ is 0.0950 for the corrugated device and 0.0820 for the planar device (evaluated at resolution 200, compared with 0.0934 at resolution 120 in Figure 3c). Weighted by the emission spectrum used in Figure 4a,b, $LEE_{15°}$ is 0.0720 for the corrugated device and 0.0555 for the planar device. Away from 530 nm, the planar device loses $LEE_{15°}$ faster than the corrugated device, so the relative advantage of the corrugated device grows toward both shorter and longer wavelengths.

In the corrugated device, the grating adds diffracted waveguide modes to the forward emission, whereas the planar device relies only on the Fabry–Pérot resonance of the cavity between its two Ag layers. Because this resonance lies inside ±15° only near 530 nm, the forward emission of the planar device is limited to a narrow wavelength range (Figure 4d, left). In the radiance along the $k_x$ axis, the resonance appears as a single curved band that shifts to shorter wavelengths at larger angles and reaches $k_x = 0$ near 530 nm. Thus, at shorter wavelengths, it leaves the ±15° range, and at longer wavelengths, no emission angle satisfies the resonance condition and the emission is weak at all angles.

In the corrugated device (Figure 4d, right), the Fabry–Pérot band is broken up, and two sharp lines form an X centered on $k_x = 0$ that stays within ±15° over nearly the whole range of 460–600 nm. These lines are a TE waveguide mode diffracted by the grating into the +1st and −1st orders. A mode diffracted in this way leaves the device at $\sin \theta_{air} = \pm(n_{eff} - \lambda/P)$, where $n_{eff}$ is the effective index of the mode. At 530 nm, this direction lies close to the normal (±4°, Figure 4b), and in the $k_x$–$k_y$ plane, the same mode forms the two arcs in Figure 4a. Because the diffracted lines remain inside ±15° even at wavelengths where the Fabry–Pérot band has left this range, the corrugated device has a higher $LEE_{15°}$ than the planar device at every wavelength (Figure 4c).

The power density at 530 nm, resolved in the normalized wavevector magnitude $u = |\mathbf{u}|$, confirms that the forward peaks originate from trapped waveguide light (Figure 4e). First-order diffraction shifts the strongest waveguide peak at $u = 0.938$ ($n_{eff} = u \, n_{org} = 1.407$) to an outcoupled peak at $u = 0.050$ (4.3° in air, consistent with Figure 4b), and the shift equals the grating vector, $\lambda/(P \, n_{org}) = 0.892$ in units of $n_{org}k_0$, within the width of the peaks. Near $u = 0.050$, the outcoupled power exceeds the power emitted at the same $u$, because it originates from the waveguide mode. The second waveguide peak, at $u = 0.880$, is shifted almost to the normal in the same way. Modal analysis of the planar stack without the grating layer identifies the two peaks as the TE ($n_{eff} = 1.407$) and TM ($n_{eff} = 1.298$) waveguide modes (Section S5, Table S2, Figure S3). The grating thus adds waveguide light, which would remain trapped in a planar device, to the forward emission.

### 3.4. Directional Emission of the Freeform GaP Metagrating Device

Privacy and automotive displays need emission directed to one side of the surface normal rather than to the front. **Figure 5** shows a device optimized for this directional emission. The target range covers polar angles $\theta \geq 20°$ on the $+x$ side ($k_x > 0$), and the undesired range is its mirror image on the $-x$ side. The FoM is $\mathrm{LEE_{target}} - w\,\mathrm{LEE_{undesired}}$ (Section 2.3), and we denote $\mathrm{LEE_{target}}$ and $\mathrm{LEE_{undesired}}$ of the final design by $T$ and $U$.

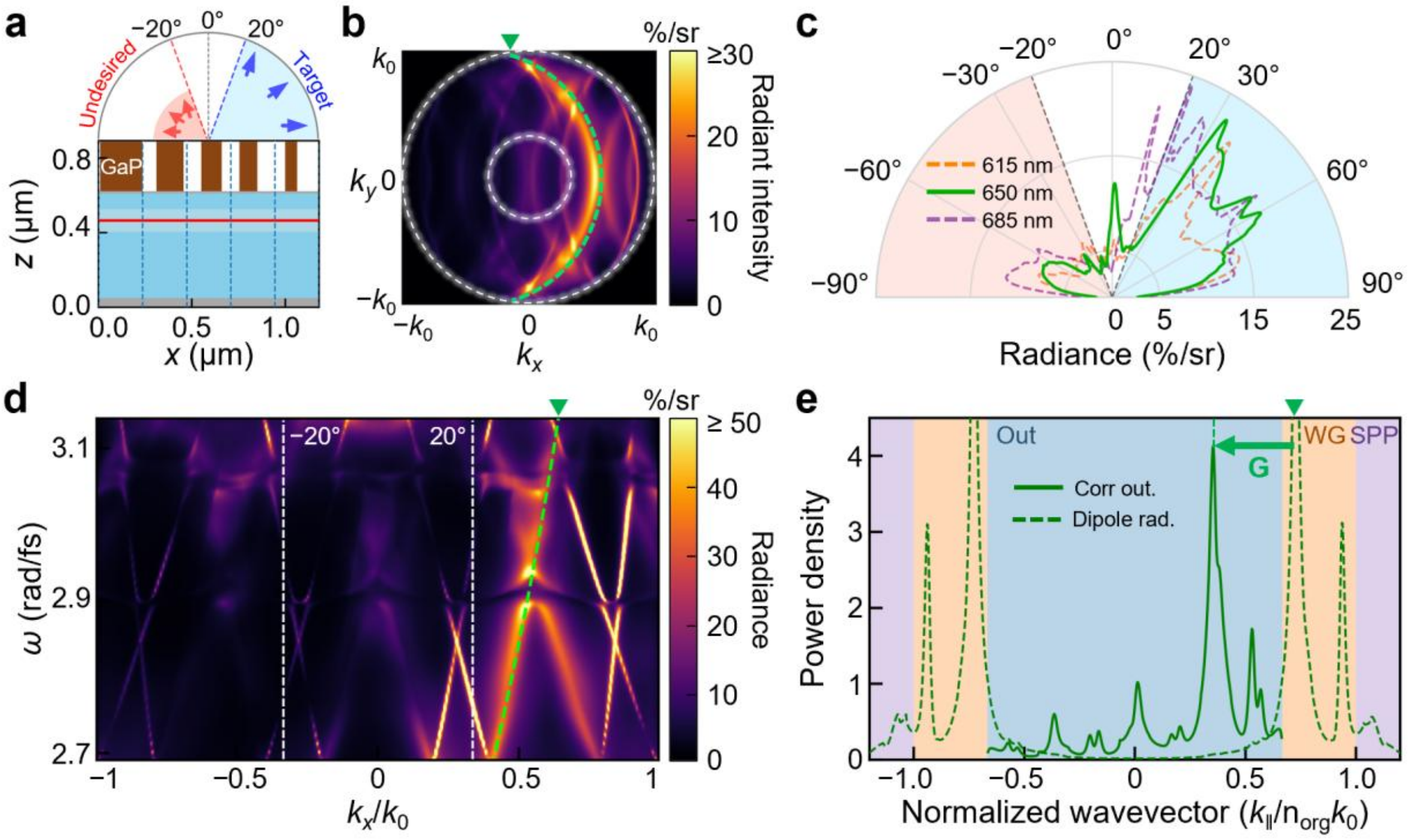

**Figure 5. Directional emission of the freeform GaP metagrating device.** (a) Target (blue; $\theta \geq 20°$ for $k_x > 0$) and undesired (red; $k_x < 0$) angular ranges (top), and one unit cell of the optimized five-pillar GaP metagrating device (bottom; vertical dashed lines, five equal subdivisions; red line, dipole plane). (b) Far-field radiant intensity (%/sr) at 650 nm; values above 30%/sr are saturated. White dashed circles, $\theta = 20°$ and $90°$; green dashed arc (▼), −1st-order diffraction circle of the planar mode with $n_{eff} \approx 1.08$, crossing $k_y = 0$ at $\theta = 31.8°$. (c) Radiance (%/sr) at 615, 650, and 685 nm, averaged over each half of the far field as in Figure 4b; shading, target (blue) and undesired (red) ranges; dashed lines, ±20°. (d) Radiance along $k_y = 0$ versus $k_x/k_0$ and $\omega$ (600–700 nm, 1-nm steps); values above 50%/sr are saturated; white dashed lines, ±20°; green dashed curve (▼), −1st-order line of the planar mode with $n_{eff}$ traced over frequency (1.15 at 600 nm to 1.00 at 700 nm). (e) Power density at 650 nm along $k_x$ versus signed $u$ (solid, outcoupled; dashed, emitted; as in Figure 4e). Green arrow (▼), −1st-order shift by the grating vector ($\Delta u = 0.367$) from $u = 0.718$ to $0.351$ (31.8° in air).

In this device, a GaP metagrating lies on top of the semitransparent 12 nm Ag electrode, with the organic layers and the Ag substrate below it. Each unit cell contains five pillars whose left and right edges are optimized independently, together with the period, the grating height, and the organic-layer thicknesses, at a wavelength of 650 nm. With ten independent pillar edges in each period, this metagrating is a one-dimensional freeform metasurface that directs light into selected diffraction orders.[51,52] Starting from a random initial structure, the optimization converged to $P = 1180$ nm, a grating height of 265 nm, and organic layers of 85 nm above and 355 nm below the emission zone. The average pillar spacing, 236 nm, is well below the wavelength. No symmetry was imposed, but the unit cell became strongly asymmetric: the pillar widths decrease from left to right as 227, 146, 110, 96, and 64 nm (Figure 5a).

We evaluate the device without loss at $M = 15$, larger than the $M = 10$ used in the optimization. At $M = 30$, $T$ and $U$ stay within 2.5% and 10%, respectively, of their values at $M = 15$ (Section S9, Figure S7b). The truncation during the optimization raises mainly $T$, whereas $U$ hardly changes, so the directionality is not an artifact of the truncation. For single $x$-, $y$-, and $z$-oriented dipoles in this device, the far-field patterns calculated by the DMM also agree well with FDTD (Figure S2b). At 650 nm, the device emits $T = 0.190$ into the target range and $U = 0.066$ into the undesired range, a ratio of 2.9, out of a total LEE of 0.279 (Figure 5b). The emission is concentrated in a bright arc on the $+k_x$ side, outside the 20° circle, and no comparable feature appears on the $-k_x$ side. This arc is light diffracted by the metagrating, as discussed below. The asymmetry persists at 615 and 685 nm, although the device was optimized only at 650 nm (Figure 5c), with $T/U = 2.2$ and 2.3, respectively.

The bright arc on the target side (Figure 5b) is the −1st-order diffraction of a planar mode with $n_{\mathrm{eff}} \approx 1.08$ at 650 nm. Light propagating in the device with $n_{\mathrm{eff}}$ along $\pm x$ and diffracted by the metagrating into the ∓1st order leaves the device at $\sin \theta_{\mathrm{air}} = \pm(n_{\mathrm{eff}} - \lambda/P)$, so the two directions of propagation give mirror-image lines. In the radiance along the $k_x$ axis (Figure 5d), a broad bright band on the $+k_x$ side follows the −1st-order line of this mode and stays outside +20° from 600 to 700 nm, whereas only weak lines are visible at the mirror position on the $-k_x$ side. In the $k_x$–$k_y$ plane, the −1st-order diffraction condition gives a circle (green dashed line in Figure 5b) that traces the bright arc and crosses $k_y = 0$ at 31.8°, inside the target range.

The power density at 650 nm along the $k_x$ axis shows that this light would remain trapped in a planar device (Figure 5e). Along this axis, where $u$ carries the sign of $k_x$, the emitted power (dashed line) is nearly symmetric in $\pm u$, and its strongest peaks lie at $|u|$ between $1/n_{\mathrm{org}}$ and 1, outside the air light cone. The metagrating shifts the peak at $u = 0.718$ ($n_{\mathrm{eff}} = u\, n_{\mathrm{org}} = 1.08$) by the grating vector, $\lambda/(P\, n_{\mathrm{org}}) = 0.367$, to the highest outcoupled peak (solid line) at $u = 0.351$, that is, 31.8° in air. The mirrored process, from $u = -0.718$ to $-0.351$, produces no outcoupled peak of comparable height, although the dipoles emit nearly the same power at $\pm u$. The asymmetric unit cell thus diffracts the trapped light much more strongly into the target side than into the undesired side.

Most of $T$ (87%) and almost all of $T - U$ (99%) come from light that a planar device would trap, according to a reciprocal calculation that resolves the emission by the in-plane wavevector at which the light is emitted (Section S6, Figure S4, Table S3). The remaining 13% of $T$ comes from light emitted inside the air light cone. The design in Figure 5 therefore produces directional emission mainly by extracting trapped light into one side.

Depending on the initial structure, the same directional target is reached through different mechanisms (Section S7, Table S4). The design in Figure 5, with the third-highest FoM at $M = 15$, is the result of one of 11 optimizations that differ only in the random initial structure. In the design with the fifth-highest FoM (Figure S5), by contrast, most of the target-side emission (63%) comes from light emitted inside the air light cone and redirected by the first diffraction order of a blaze-like (width-graded) unit cell[53,54] whose pillar-width slope is opposite to that in Figure 5 (Section S6, Table S3).

In both mechanisms, the layer stack and the metagrating act together. The direction of the extracted light, $\sin \theta_{\mathrm{air}} = n_{\mathrm{eff}} - \lambda/P$, depends on the grating period and on the effective index of the light guided in the stack, which is set by the layer thicknesses. The metagrating, in turn, determines into which side this light is diffracted.

To test whether the layer stack and the metagrating can be designed one after the other, we compared holistic design, which optimizes the metagrating and the layer thicknesses together (referred to as co-design below), with a sequential one, starting from the same 11 initial gratings and using the same FoM. In the sequential procedure, the organic-layer thicknesses were first set to maximize the planar-device LEE calculated with the dipole model of Chance, Prock, and Silbey.[39] With these thicknesses fixed, only the metagrating was then optimized with a stand-alone RCWA model, which illuminates the isolated metagrating with the angular distribution emitted by the planar device. We also tested a cavity-fixed procedure, in which the organic-layer thicknesses were kept at the same planar optimum while only the metagrating was optimized with the full DMM (**Figure 6a**). All final structures were evaluated with the full DMM under the same conditions as Figure 5 ($M = 15$, resolution 80, Section S8).

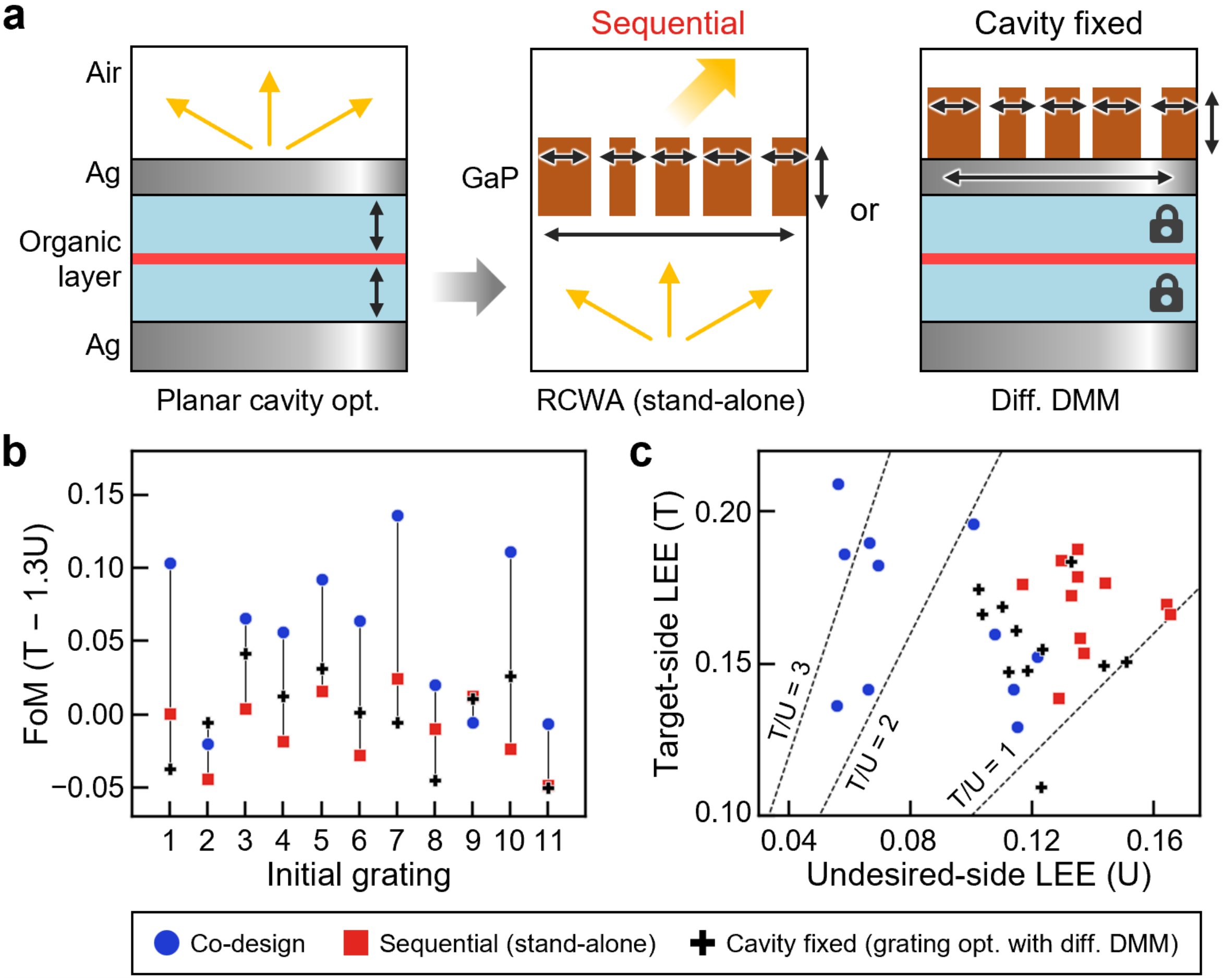

**Figure 6. Comparison of the co-design with the sequential and cavity-fixed procedures for 11 initial gratings.** (a) Procedures compared with the co-design (Figure 5); double arrows, optimized dimensions; locks, fixed layer thicknesses. (b) FoM = $T - 1.3U$ of the final structure for each initial grating; lines connect results from the same initial grating; initial grating 1 gives the device of Figure 5. (c) $T$ (LEE into the target range) versus $U$ (LEE into the undesired range; ranges as in Figure 5a); dashed lines, $T/U$ = 1, 2, and 3 (FoM = 0 at $T/U$ = 1.3).

For 10 of the 11 initial gratings, the co-designed structure reached a higher FoM than the sequential one (Figure 6b). The 11 co-designed structures reached FoM values of up to 0.137, with a mean of 0.056, whereas the sequential procedure reached at most 0.025, with a mean of −0.011. The advantage comes mainly from the undesired side: in the $T$–$U$ plane (Figure 6c), the three procedures reach similar target-side LEEs, but the co-designed structures leave less undesired emission. Six of them lie beyond $T/U$ = 2, whereas none of the sequential or cavity-fixed structures does. Even when the metagrating was optimized with the full DMM, the cavity-fixed procedure gave a lower FoM than the co-design for 9 of the 11 initial gratings. The co-designed structures ended with organic layers of 27–268 nm above and 28–355 nm below the emission zone, whereas both other procedures fix them at 35 and 18 nm.

Three other versions of the sequential procedure, with normal-incidence illumination, with the organic layer and the Ag electrode added to the metagrating model, or with a second-order cavity, reached at most 0.028, and the co-design gave a higher FoM for at least 8 of the 11 initial gratings in each case (Section S8, Table S5). Moreover, the stand-alone model underestimated the undesired emission of the sequential designs: the full DMM gave a higher $U$ for 10 of the 11 (Figure S6).

The comparison points to two requirements for directional emission that the sequential procedure, commonly used to design grating outcouplers (Section 1), does not meet. First, the layer stack that works best with the metagrating is not the planar optimum: the co-designed thicknesses spread far from the planar values, and keeping the planar thicknesses lowered the FoM even when the metagrating was optimized with the full DMM. Second, a model of the metagrating alone underestimates the undesired emission and therefore overestimates the directionality that the complete device achieves. A directional design thus needs both a model of the full device and the freedom to change the metagrating and the layer stack together. Meeting both requirements calls for the gradient of a full-device figure of merit with respect to all structural parameters, which the differentiable DMM provides.

# 4. Conclusion

In conclusion, we have developed a differentiable diffraction matrix method that makes it practical to design the metasurface and the layer stack of an LED together. Because each parallel worker needs little memory, the gradient with respect to all structural parameters is computed on a single workstation in reasonable time, which enabled the inverse design of model OLEDs for both forward and directional emission. The comparison with the sequential procedure shows why designing them together matters for directional emission: the layer stack that works best with a metagrating is not the one optimized for a planar device, and a model of the metagrating alone underestimates the emission into undesired directions. These results suggest that directional LEDs should be designed holistically, using a model of the full device.

The present results are limited to one-dimensional gratings, but the approach can be extended to two dimensions, because the original DMM has already been validated for two-dimensional corrugations[19] and the wavevectors can again be divided into independent groups. The computational cost will be considerably higher, because the diffraction matrices of a two-dimensional grating are much larger, and further acceleration of the RCWA calculation will be needed. Two-dimensional metasurfaces could confine the emission in both $k_x$ and $k_y$, for example to the horizontal and vertical viewing ranges of an automotive or privacy display. A chiral unit cell could also make the emitted light circularly polarized,[55,56] which would reduce the loss at the circular polarizer that OLED displays use to suppress ambient reflection.[57,58]

# Use of Generative AI

During the preparation of this work, the authors used Claude (Anthropic) to assist with writing, language editing and code development. The authors reviewed, verified and edited all content and take full responsibility for the publication.

# Acknowledgements

This work was supported by LG Display under LGD-KAIST Incubation Program (C2026003431). This work was also supported by the National Research Foundation of Korea (NRF) grant funded by the Korean government (MSIT) (Grant No. RS-2024-00416583, RS-2024-00414119, RS-2026-25621181) and the InnoCORE program of the Ministry of Science and ICT (PICORE Center (Photonic artificial Intelligence COmputing REsearch Center), N10260101).

## Conflict of Interest

This work was funded in part by LG Display. The authors declare no other conflict of interest.

## Data Availability Statement

The data and the code of the differentiable DMM that support the findings of this study are available from the corresponding author upon reasonable request.

# Supporting Information for

# Holistic Inverse Design of Metasurface-Integrated Light-Emitting Diodes Using a Differentiable Diffraction Matrix Method

*Jinwoo Song*[1,†], *Chanhyung Park*[1,2,†], *Jeong Min Shin*[1,2], *and Min Seok Jang*[1,*]

[1]School of Electrical Engineering, Korea Advanced Institute of Science and Technology (KAIST), Daejeon, 34141, Republic of Korea

[2]KAIST InnoCORE PICORE Center (Photonic artificial Intelligence COmputing REsearch Center), Korea Advanced Institute of Science and Technology (KAIST), Daejeon, 34141, Republic of Korea

[*]E-mail: jang.minseok@kaist.ac.kr

[†]J. Song and C. Park contributed equally to this work.

# S1. Power Densities in the Diffraction Matrix Method

This section summarizes the expressions of the original DMM[1] that are used in Section 2.1. The total power emitted by a dipole with moment $p_0\hat{\boldsymbol{p}}$ is obtained by integrating the power dissipation density $K(\mathbf{u})$ over the normalized in-plane wavevector $\mathbf{u} = \mathbf{k}/(n_{org}k_0)$:

$$F = \frac{n_{org}^2 k_0^2}{4\pi^2} \iint_{-\infty}^{\infty} K(\boldsymbol{u}) du_x du_y \tag{S1}$$

where $n_{org}$ is the refractive index of the organic layer. The power dissipation density is given by the field at the dipole position $\mathbf{r}_0$:

$$K(\boldsymbol{u}) = \frac{1}{2} \omega p_0 \hat{\boldsymbol{p}} \cdot \mathrm{Im}\{\boldsymbol{E}_{emit}(\boldsymbol{u}) e^{i\boldsymbol{k}\cdot\boldsymbol{r}_0}\} \tag{S2}$$

Here, $\mathbf{E}_{emit}$ is the total electric field at $\mathbf{r}_0$, the superposition of the primary emission and the secondary waves generated by multiple reflections at the top and bottom interfaces. The amplitude vectors of the secondary upward ($\mathbf{A}_{up}$) and downward ($\mathbf{A}_{down}$) waves follow from scattering-matrix algebra:

$$\boldsymbol{A}_{up} = \boldsymbol{P}_-\boldsymbol{R}_-(\boldsymbol{I} - \boldsymbol{C}_+\boldsymbol{C}_-)^{-1}(\boldsymbol{P}_-\boldsymbol{X}\boldsymbol{A}_- + \boldsymbol{C}_+\boldsymbol{P}_+\boldsymbol{X}\boldsymbol{A}_+) \tag{S3}$$

$$\boldsymbol{A}_{down} = \boldsymbol{P}_+\boldsymbol{R}_+(\boldsymbol{I} - \boldsymbol{C}_-\boldsymbol{C}_+)^{-1}(\boldsymbol{P}_+\boldsymbol{X}\boldsymbol{A}_+ + \boldsymbol{C}_-\boldsymbol{P}_-\boldsymbol{X}\boldsymbol{A}_-) \tag{S4}$$

where $\mathbf{X}$ is a diagonal phase matrix encoding the dipole position, $\mathbf{A}_\pm$ are the amplitudes of the initial emission, $\mathbf{P}_\pm$ are the diagonal propagation matrices of the uniform organic layers above (+) and below (−) the emission plane, $\mathbf{R}_\pm$ are the diffraction matrices of the top and bottom interfaces, and $\mathbf{C}_\pm = \mathbf{P}_\pm\mathbf{P}_\mp\mathbf{R}_\pm$ describe the round trips between the interfaces. The amplitude vector of the waves reaching the top surface is

$$\boldsymbol{A}_{top} = (\boldsymbol{I} - \boldsymbol{C}_-\boldsymbol{C}_+)^{-1}(\boldsymbol{P}_+\boldsymbol{X}\boldsymbol{A}_+ + \boldsymbol{C}_-\boldsymbol{P}_-\boldsymbol{X}\boldsymbol{A}_-) \tag{S5}$$

and gives the outcoupled power density $K_{out}(\mathbf{u})$ through $\mathbf{A}_{out} = \mathbf{T}_+\mathbf{A}_{top}$ (Section 2.1). Averaging over the lateral position of the dipole within one period removes the interference between waves emitted at different in-plane wavevectors, so their contributions to $K_{out}(\mathbf{u})$ are added as powers. Integrating $K_{out}(\mathbf{u})$ in the same way as $K(\mathbf{u})$ gives $F_{out}$.

## S2. Verification of the Gradient

Table S1 compares the gradients of $LEE_{15°}$ obtained by AD with central finite differences for the structure of Park et al.[1] (Section 3.1), without loss and with $M = 10$ and a resolution of 10. The finite-difference step was $10^{-5}$ for the duty cycle and $10^{-4}$ nm for the other parameters, and the organic-layer thickness was varied with the emitter position fixed relative to the grating. The two gradients agree to within a relative difference of $5 \times 10^{-9}$ for all four parameters. Because of the low resolution, the gradient values themselves are not converged; the table verifies only that AD and finite differences give the same gradient for the same calculation. For separate test structures with the grating on the top or the bottom side, the gradients with respect to two duty cycles, the period, and four layer thicknesses agree with finite differences to within $8 \times 10^{-8}$ (650 nm, $M = 6$, resolution 4).

**Table S1.** Gradients of $LEE_{15°}$ for the structure of Park et al. obtained by AD and by central finite differences.

| Parameter | AD | Finite difference | Relative difference |
| --- | --- | --- | --- |
| Duty cycle $D$ | $-4.44939 \times 10^{-2}$ | $-4.44939 \times 10^{-2}$ | $4.9 \times 10^{-9}$ |
| Period $P$ [$nm^{-1}$] | $3.43884 \times 10^{-3}$ | $3.43884 \times 10^{-3}$ | $1.3 \times 10^{-9}$ |
| Grating height $t$ [$nm^{-1}$] | $2.09290 \times 10^{-3}$ | $2.09290 \times 10^{-3}$ | $8.4 \times 10^{-11}$ |
| Organic-layer thickness [$nm^{-1}$] | $2.91234 \times 10^{-3}$ | $2.91234 \times 10^{-3}$ | $1.2 \times 10^{-10}$ |

## S3. Optimization of the Grating Period Alone with and without Loss

To show the effect of the absorption added during the optimization in the simplest setting, only the grating period was optimized for the device in Figure 3a,b: air / 12 nm Ag / 130 nm organic layer / 120 nm emission zone with the dipoles at its center / 110 nm organic layer / 50 nm Ag grating (duty cycle 0.5, gaps filled with the organic material) / Ag substrate. The FoM was $LEE_{15°}$ at 530 nm. Starting from $P = 400$ nm, the period was optimized for 50 iterations with Adam, once with absorbing organic layers ($\varepsilon + 0.02i$, emission zone without loss) and once without loss; the layer thicknesses and the duty cycle were fixed.

Figure S1b shows $LEE_{15°}$ as a function of the period. Without loss, the landscape has its maximum of 4.20% at $P = 426$ nm, but it is covered with fine ripples: 16 local maxima spaced about 5 nm apart, which originate from the discrete $\mathbf{u}$ grid of the DMM. Over $P = 300–500$ nm (Figure 3a), the ripple repeats every 4.79 nm, close to the 4.77 nm expected from the spacing of the $\mathbf{u}$ grid. With loss, the ripples almost vanish (depth $\leq 0.03$ percentage points outside the main maximum), and the main maximum broadens from 38 nm to more than 82 nm in full width at half maximum. The local gradient of the lossy landscape therefore points toward the main maximum over a wide range of periods, whereas that of the lossless landscape is dominated by the ripples. For the same device, Figure 3a,b compare different levels of absorption over $P = 300–500$ nm. At $\mathrm{Im}\{\varepsilon\} = 0.02$, the maximum of $LEE_{15°}$ is 0.543 of the lossless maximum, and the mean is 38.7% lower. Larger absorption brings little further smoothing: at $\mathrm{Im}\{\varepsilon\} = 0.05$, the average change in $LEE_{15°}$ per 1-nm step is 1.7%, compared with 2.8% at 0.02 and 12.6% without loss (Figure 3b), whereas the maximum falls to 0.346 of the lossless maximum and the mean by 56.4%. $\mathrm{Im}\{\varepsilon\} = 0.02$ thus already gives about 90% of the reduction in roughness between 0 and 0.05.

Both optimizations took the same first steps, from 400 to 425 nm in five updates, and passed the lossless maximum at iteration 6 (Figure S1a). The lossy optimization overshot to 438 nm, returned, and converged to $P = 426$ nm. Evaluated without loss, this structure gives $LEE_{15°} = 4.20\%$, equal to the maximum of the lossless landscape. The lossless optimization did not return; it continued to 466 nm and ended at $P = 465$ nm with $LEE_{15°} = 2.11\%$, next to one of the ripple maxima ($P = 464$ nm). The lossy optimization thus ended with a lossless $LEE_{15°}$ 2.0 times that of the lossless optimization. The lossless optimization had also passed the maximum (4.19% at iteration 6); the benefit of the loss is not that it finds a better maximum but that the optimization stays at the maximum once it has reached it. With many variables, the iteration with the highest lossless LEE could only be identified by evaluating every iteration again without loss.

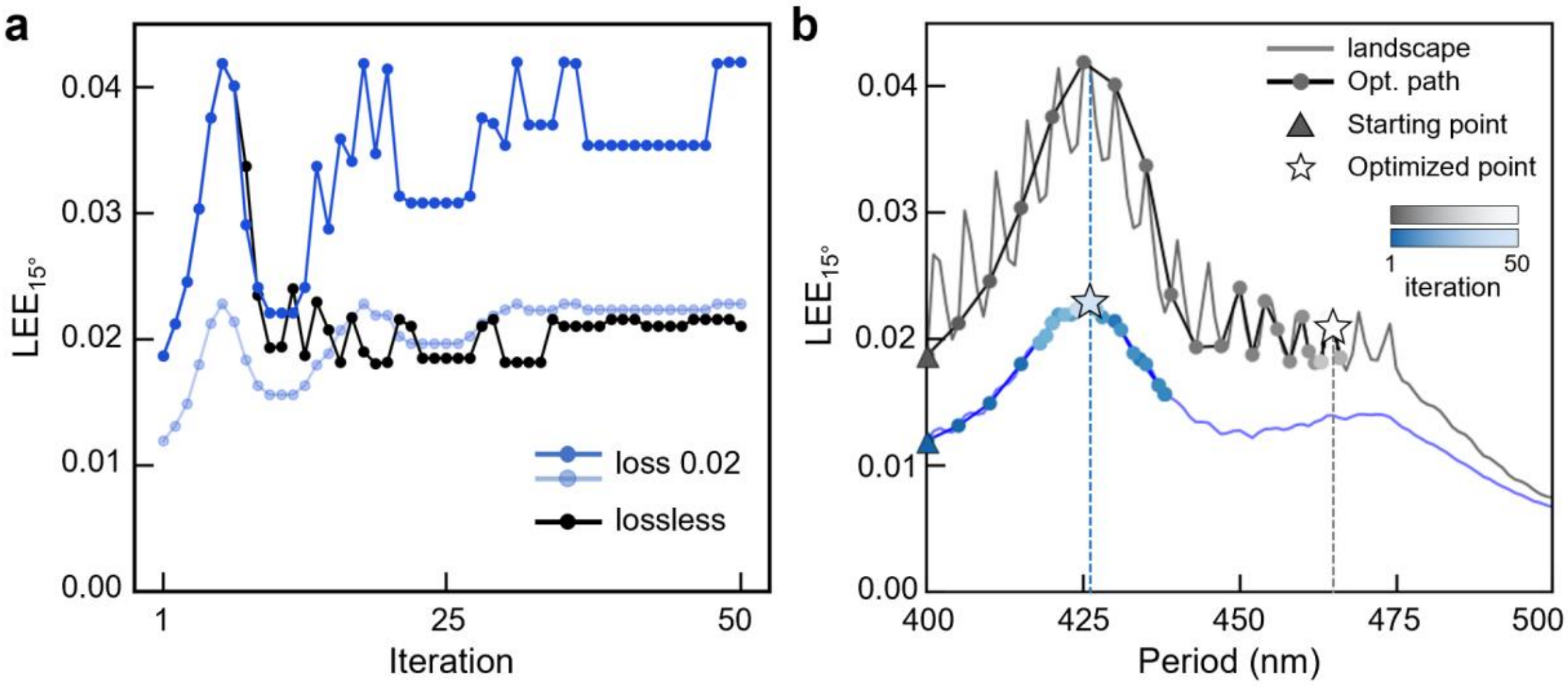

**Figure S1.** Optimization of the grating period alone (530 nm, FoM = $LEE_{15°}$). a) $LEE_{15°}$ versus iteration for the lossy optimization, evaluated with loss during the optimization (light blue) and evaluated again without loss (dark blue), and for the lossless optimization (black). b) $LEE_{15°}$ versus period without loss (gray) and with loss (blue), and the paths of the two optimizations starting from $P$ = 400 nm (triangles); the marker color changes from dark to light with the iteration. Stars, final structures; vertical dashed lines, their periods.

## S4. Comparison with FDTD for Single Dipoles

Figure S2 compares the far-field patterns of single $x$-, $y$-, and $z$-oriented dipoles calculated by FDTD and by the DMM for the corrugated device in Figure 4 and the device in Figure 5. Each dipole is placed at one lateral position in the emission plane, without the averaging over positions and orientations used in the main text. For both devices and all three orientations, the DMM agrees well with FDTD in the position and shape of the main features, including the stronger emission on the $+k_\mathrm{x}$ side for the device in Figure 5. The narrow diffraction lines are sharper in the DMM, which assumes an infinitely periodic structure, than in FDTD, where the calculation domain is finite.

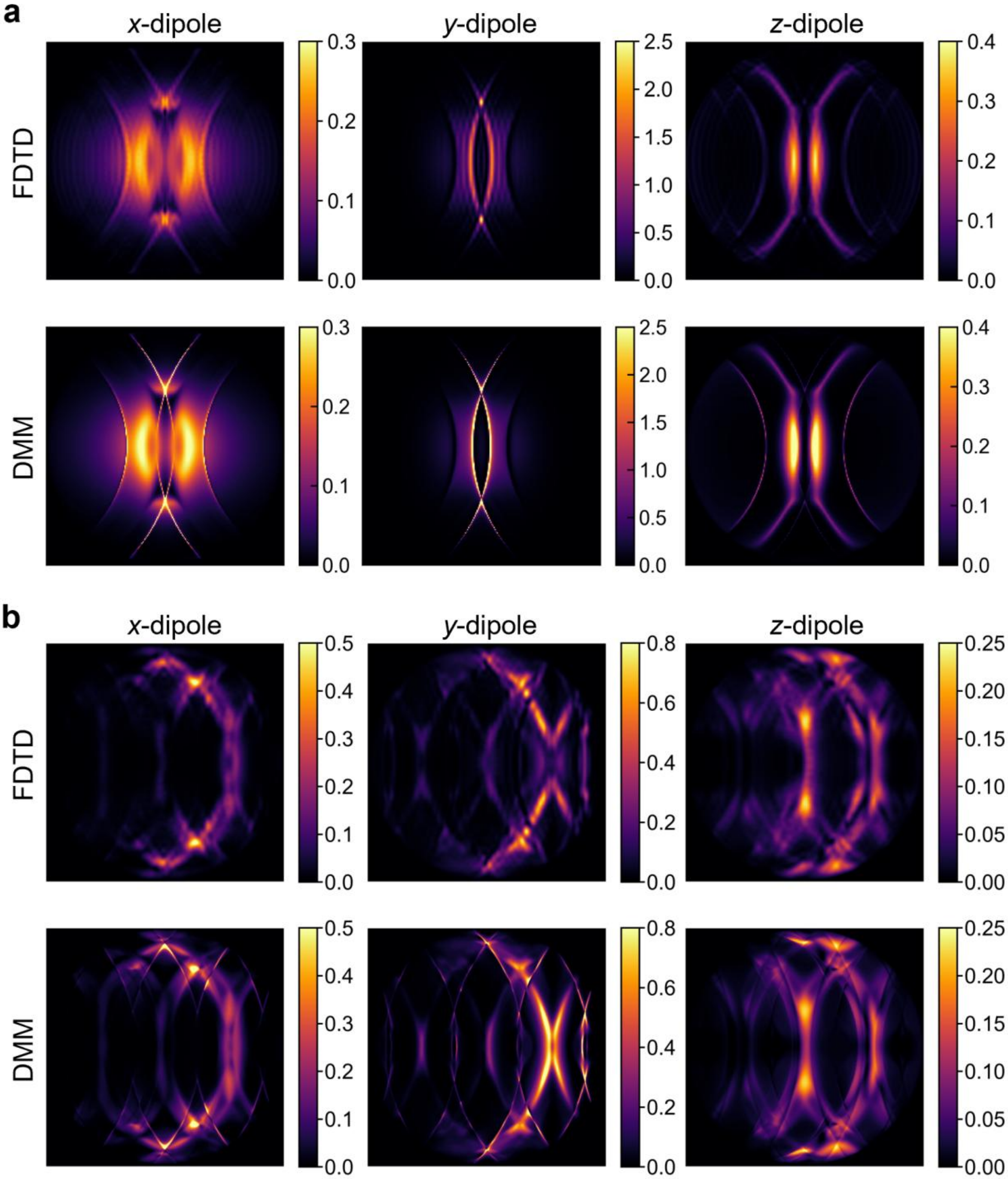

**Figure S2.** Far-field radiant intensity (1/sr), normalized to the total dipole power, of single $x$-, $y$-, and $z$-oriented dipoles calculated by FDTD (upper rows) and by the DMM (lower rows). a) Corrugated device in Figure 4 at 530 nm. b) Device in Figure 5 at 650 nm. The horizontal and vertical axes are $k_x$ and $k_y$, each from $-k_0$ to $k_0$. The FDTD and DMM panels for each dipole share the same color range; values above the range are saturated.

## S5. Modes of the Planar Stack without the Grating Layer

To identify the waveguide peaks in Figure 4e, we calculated the power dissipation of the planar stack obtained by removing the grating layer from the corrugated device, so that the lower organic layer lies directly on the Ag substrate. Figure S3a shows the result at 530 nm, and Table S2 lists the peaks. A vertical dipole excites only TM modes, so the peaks that are absent from its curve are TE modes. Peaks 4 (TM) and 5 (TE) correspond to the two waveguide peaks in Figure 4e (Section 3.3). The TM peak appears at a larger $u$ in Figure 4e (0.880, compared with 0.865 in Table S2) because its effective index in the corrugated device depends on the azimuth and Figure 4e is an azimuthal average. In the emitted power in Figure 4e, a fraction of 0.687 lies in the waveguide peaks between $u = 1/n_{\mathrm{org}}$ and 1. In Figure S3b, modes 2–5 are shifted by the grating vector and overlaid on the far field of the corrugated device. The shifted modes 4 and 5 pass close to the normal, and mode 5 follows one of the two bright arcs; the other arc is its mirror image, diffracted into the opposite order. If the dispersion of $n_{\mathrm{eff}}$ is neglected, a diffracted mode crosses $k_{\mathrm{x}} = 0$ in Figure 4d at $\lambda = n_{\mathrm{eff}}P$, near 555 nm for mode 5. Along $k_{\mathrm{x}}$, the TM mode has a lower effective index than the TE mode, so its lines cross at a shorter wavelength, near 500 nm.

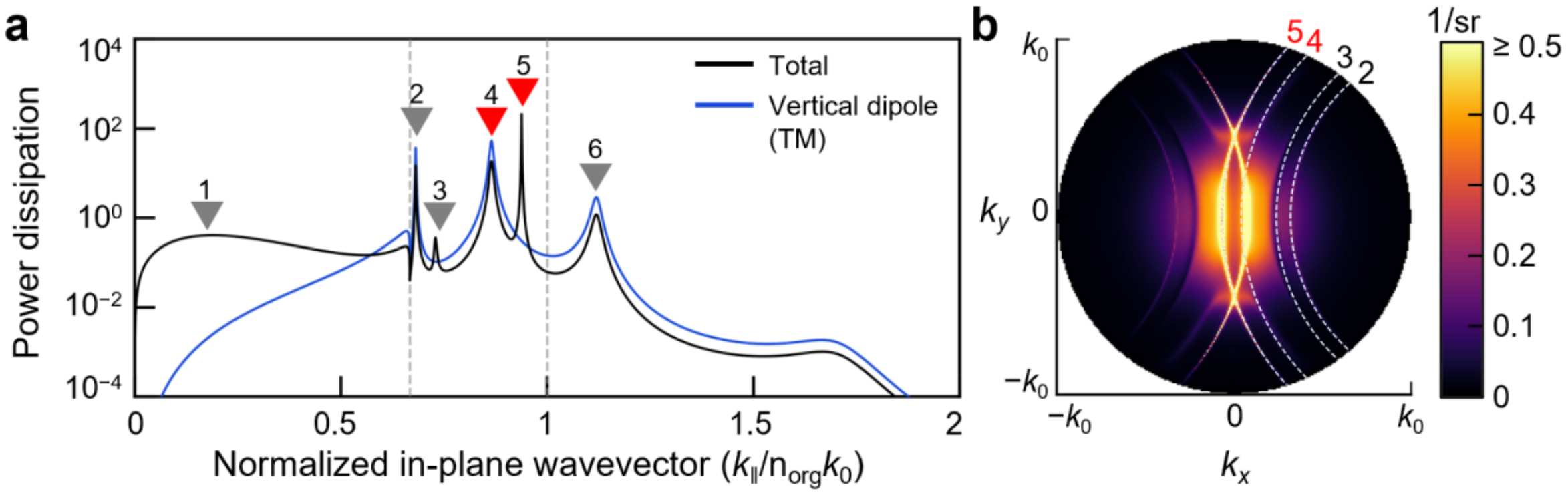

**Figure S3.** Modes of the planar stack without the grating layer at 530 nm. a) Power dissipation versus $u$, averaged over the dipole orientations (black) and for a vertical dipole (blue). Vertical dashed lines, $u = 1/n_{\mathrm{org}}$ and 1. Triangles, peaks in Table S2; red, the two modes identified in Figure 4e. b) Far-field radiant intensity (1/sr) of the corrugated device at 530 nm; values above 0.5 are saturated. White dashed lines, modes 2–5 diffracted into the +1st order (circles centered at $k_{\mathrm{x}} = (\lambda/P)k_0$ with radius $n_{\mathrm{eff}}k_0$).

**Table S2.** Peaks in Figure S3a. Outcoupled, $u < 1/n_{\mathrm{org}}$; WG (waveguide), $1/n_{\mathrm{org}} < u < 1$; SPP, $u > 1$.

| Peak | $u$ | $u$ range | Polarization | $n_{\mathrm{eff}}$ |
| --- | --- | --- | --- | --- |
| 1 | 0.190 | Outcoupled | TE | 0.285 |
| 2 | 0.681 | WG | TM | 1.021 |
| 3 | 0.729 | WG | TE | 1.094 |
| 4 | 0.865 | WG | TM | 1.298 |

| Peak | $u$ | $u$ range | Polarization | $n_{eff}$ |
| --- | --- | --- | --- | --- |
| 5 | 0.938 | WG | TE | 1.407 |
| 6 | 1.119 | SPP | TM | 1.679 |

## S6. Reciprocal Decomposition of the Directional Emission

To identify the origin of the directional emission in Figure 5, we used reciprocity.[2,3] A plane wave is incident from air in the direction $\mathbf{s} = (s_x, s_y)$, where $s_x$ and $s_y$ are the in-plane components of the unit wavevector in air, and the field intensity $|\mathbf{E}|^2$ at the dipole plane is resolved into the diffraction orders $m$ of the grating. By reciprocity, the contribution of order $m$ equals the power that dipoles emit at the in-plane wavevector $\mathbf{q} = (s_x - m\lambda/P, s_y)$, in units of $k_0$, into the direction $\mathbf{s}$. We group the contributions into four channels: direct ($m = 0$), steered (light redirected by the first order, with $\mathbf{q}$ inside the air light cone, $q_x = s_x - \mathrm{sign}(s_x)\ \lambda/P$), other radiative (the remaining orders with $|\mathbf{q}| < 1$), and trapped ($|\mathbf{q}| \geq 1$), which a planar device would not emit into air. The calculation uses the same highest diffraction order as the DMM evaluation of Figure 5 ($M = 15$) on a two-dimensional grid of incidence directions with $\Delta\sin\theta = 0.01$, and the contributions integrated over $\theta \geq 20°$ on each side are scaled to $T$ and $U$ from the DMM. With a single factor that matches the total over the light cone to the DMM LEE (27.88%), the reciprocal calculation gives 19.68% and 6.17% for the two sides (DMM: 18.97% and 6.62%). The two calculations agree within 0.2 percentage points in every 10° polar-angle bin; part of the difference in $T$ comes from the angular integration of the reciprocal map ($k$-grid cut at $\sin\theta = 0.98$), and the remainder is spread over all angles.

Figure S4 shows the decomposition of the design in Figure 5 at 650 nm. Of $T = 18.97\%$, 16.47% comes from trapped light, 1.56% from other radiative orders, 0.56% from the direct order, and 0.39% from the steered order; of $U = 6.62\%$, the corresponding values are 4.22%, 0.37%, 0.71%, and 1.32%. The steered order thus contributes more to the undesired side than to the target side, and the trapped light accounts for 99% of the difference $T - U$ (Table S3). Along $\varphi = 0$, the reciprocal result agrees with the outcoupled power density $K_{out}$ of the DMM with a correlation coefficient of 0.954.

For comparison, Table S3 lists the same decomposition for the design that reached the fifth-highest FoM among the 11 optimizations (Section S7). For this design, the reciprocal calculation used $M = 45$ and $\Delta\sin\theta = 0.04$. For the design in Figure 5, changing these settings ($M = 15$ to 45, $\Delta\sin\theta = 0.01$ to 0.04) changed the channel shares by less than 1 percentage point, much less than the differences between the two designs. For this design, the contributions were scaled by a single factor so that their total matches the total LEE of a DMM evaluation with $M = 24$; the resulting $T = 18.4\%$ and $U = 8.9\%$ agree with $T$ and $U$ of that evaluation (18.6% and 9.0%) within 0.2 percentage points. Scaling each side to the DMM instead, as for the design in Figure 5, changes only the shares of $T - U$ (steered 103%, direct 4%, other radiative −5%, trapped −3%), not the conclusions below. Both cells are asymmetric, with opposite slopes of the pillar widths (Figure 5a and Figure S5a), and each favors one of the two first diffraction orders: the design in Figure 5 favors the order that brings trapped light to the target side and sends the cone emission to the undesired side, whereas the fifth design favors the opposite order, which brings the cone emission to the target side.

In the fifth design, the steered light originates from the near-normal emission lobe of the planar cavity with the same layer thicknesses. This lobe peaks at 23° in air and belongs to the radiation continuum inside the light cone rather than to a guided-mode resonance. The first diffraction order ($\lambda/P = 0.566$) shifts this lobe toward the target side: emission normal to the surface moves to about 35°, and the whole lobe spreads over 10–75°. The steered light is 12.5 times stronger on the target side than on the undesired side. The asymmetry comes from the ordering of the pillar widths (107.8, 124.3, 165.0, and 73.3 nm, with the position of the vanished pillar left empty), not from the pillar positions. The widths increase across the cell and drop after the position of the vanished pillar, forming a sawtooth-like profile of the effective index, so that the cell acts as a blaze-like (width-graded) grating.[4,5] In a simpler measure, the target-to-undesired ratio of the steered components at $\theta = 30°$, 45°, and 60° in the $\varphi = 0$ plane (sum of s and p polarizations), the optimized cell gives 19; removing any one pillar reduces the ratio to 2–6, a mirror-symmetric cell gives 1, and the mirrored cell gives 1/19, whereas making the pillar spacing uniform with the same widths still gives 13. The trapped light is outcoupled almost equally to both sides (target-to-undesired ratio 0.84) and does not contribute to the directionality; it accounts for 47% of the undesired-side emission only because the steered light is nearly absent on that side. Light from a TE guided mode ($n_{\mathrm{eff}} \approx 1.32$) is also outcoupled, but slightly more to the undesired side, and does not contribute to the directionality either.

The field maps under plane-wave incidence show the same asymmetry (Figure S5d). The incidence angle of 55° lies in the steered channel, and no guided-mode resonance is nearby. Under +55° incidence, the field at the emission plane is strongly enhanced, whereas it remains weak under −55° incidence (Figure S5d); by reciprocity, the emission is preferentially steered toward $+\theta$. The enhanced field is therefore due to the cavity lobe coupled through the favored first diffraction order rather than to a guided mode.

**Table S3.** Shares (%) of the four channels in the emission into the target ($T$) and undesired ($U$) sides and in the difference $T - U$, for the design in Figure 5 and the design with the fifth-highest FoM ($\theta \geq 20°$). For the design in Figure 5, each side is scaled to the DMM; for the fifth design, the total is scaled to the total LEE of a DMM evaluation with $M = 24$, as in Figure S5e. The shares within each side do not depend on the scaling.

| Channel | Figure 5 design, $T$ | Figure 5 design, $U$ | Figure 5 design, $T - U$ | Fifth design, $T$ | Fifth design, $U$ | Fifth design, $T - U$ |
| --- | --- | --- | --- | --- | --- | --- |
| Direct | 2.9 | 10.7 | −1 | 12.4 | 23.1 | 2 |
| Steered | 2.0 | 19.9 | −8 | 62.7 | 10.4 | 111 |
| Other radiative | 8.2 | 5.6 | 10 | 6.0 | 19.7 | −7 |
| Trapped | 86.8 | 63.7 | 99 | 18.9 | 46.7 | −7 |

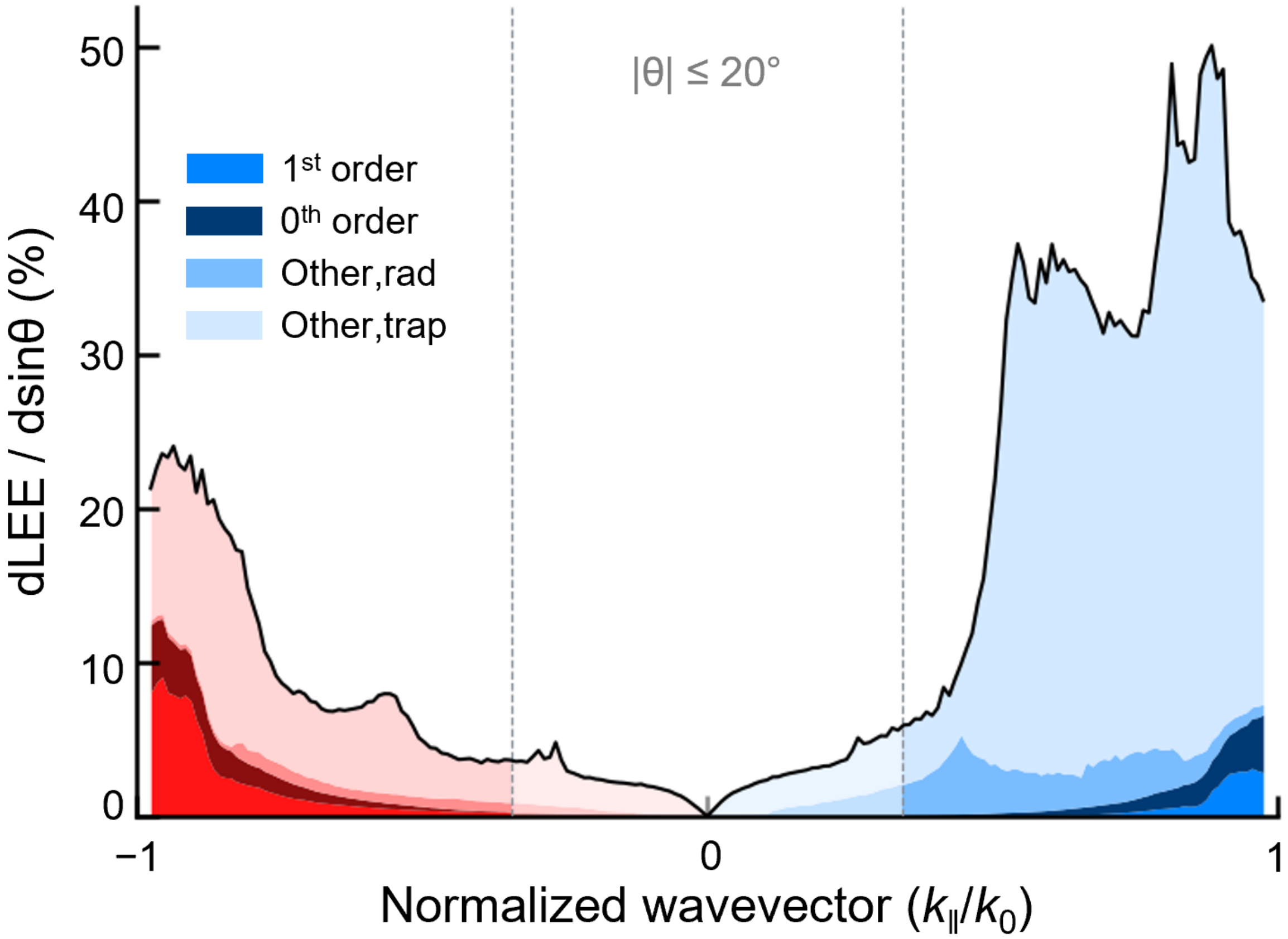

**Figure S4.** Reciprocal decomposition of the emission of the design in Figure 5 at 650 nm. On each side, the emission is integrated over half rings of constant $\theta$ (target: $k_x > 0$, blue; undesired: $k_x < 0$, red) and shown as dLEE/dsin $\theta$ versus $k_{\parallel}/k_0 = \sin \theta$, stacked by channel: steered (1st order), direct (0th order), other radiative (Other, rad), and trapped (Other, trap). Negative values on the horizontal axis denote the undesired side. Lighter colors, $|\theta| \leq 20°$, not included in $T$ and $U$. The black line is the total. The areas for $\theta \geq 20°$ are scaled to $T$ and $U$ from the DMM. Calculated with $M = 15$ and $\Delta \sin \theta = 0.01$.

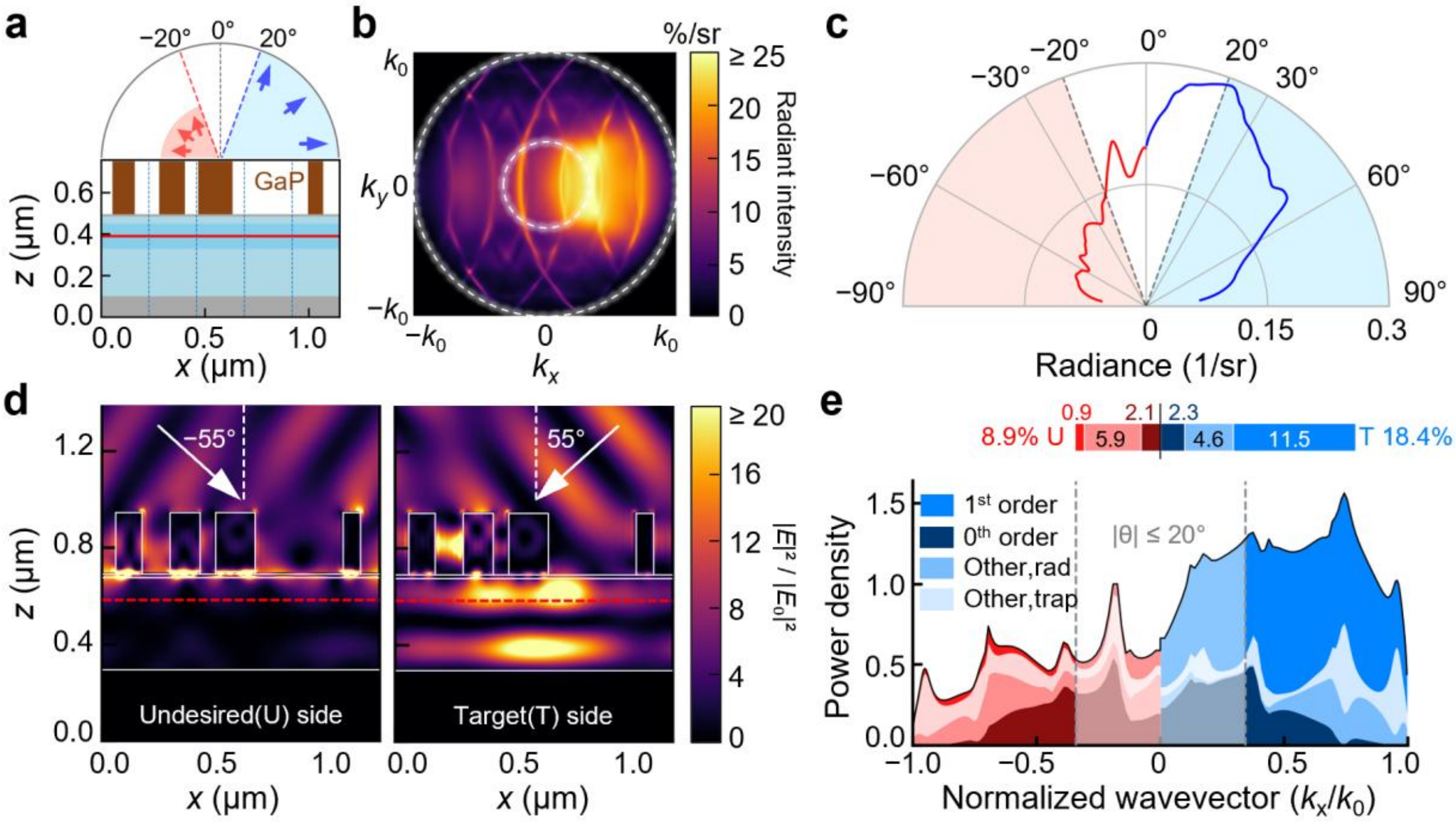

**Figure S5.** Directional emission of the design with the fifth-highest FoM (lossless, 650 nm). a) Cross-section of the unit cell ($P = 1149$ nm, four pillars). b) Far-field emission pattern. c) Polar plot of the radiance, with $\theta = \pm 20°$ marked. d) Field intensity $|\mathbf{E}|^2/|\mathbf{E}_0|^2$ for p-polarized plane waves incident at +55° and −55° in the $\varphi = 0$ plane; the red dashed line indicates the emission plane. e) Reciprocal decomposition into the four channels. Bars: emission for $\theta \ge 20°$ on each side over the two-dimensional grid of directions, scaled to the total LEE of a DMM evaluation with $M = 24$ ($T = 18.4\%$, $U = 8.9\%$); the segments labeled 4.6 and 5.9 are the sums of the other radiative and trapped channels. Curves: cross-section along $\varphi = 0°$ and 180°, with the channels named as in Figure S4; lighter colors, $|\theta| \le 20°$.

## S7. Eleven Optimizations from Random Initial Structures

The directional design in Section 3.4 was optimized 11 times with the same FoM, parameterization, and settings, starting from different initial structures in which both the metagrating and the organic-layer thicknesses (91.5–222.4 nm above and 98.6–227.3 nm below the emission zone) were chosen at random. All 11 optimizations increased the FoM, from −0.079 to 0.039 (mean −0.030) at the start to −0.003 to 0.164 (mean 0.081) at the end, with improvements of 0.039 to 0.194. The final designs reached $T$ = 0.14–0.24 and $U$ = 0.056–0.12. These values were evaluated without loss with $M = 10$, as during the optimization, and therefore differ from the values in Section 3.4, which were evaluated with $M = 15$. The design in Figure 5 (run 1 in Table S4) reached the highest final FoM with $M = 10$ and the third-highest with $M = 15$, and the design with the fifth-highest FoM in both cases is run 3. Table S4 lists the individual results.

The design with the fifth-highest FoM (run 3) started from $P$ = 1035 nm with five pillars of 105.0, 129.3, 148.9, 40.1, and 119.5 nm width and a grating height of 269.1 nm. Its fourth pillar disappeared by the tenth iteration, and the final design has four pillars of 107.8, 124.3, 165.0, and 73.3 nm width, with $P$ = 1149 nm and a grating height of 254.4 nm. Its FoM increased from −0.032 to 0.084.

**Table S4.** Results of the 11 optimizations, evaluated without loss with $M = 10$ at 650 nm ($\theta \geq 20°$, FoM = $T - 1.3U$). $P$, grating height, and organic-layer thicknesses are those of the final design. Time is the total time of the 50 optimization iterations on a workstation with two Intel Xeon Gold 6442Y CPUs and 256 GB of RAM. “FoM, end ($M = 15$)” gives the final designs evaluated under the conditions of Section 3.4 ($M = 15$, resolution 80; Table S5).

| Run | FoM, start | FoM, end | $T$ | $U$ | FoM, end ($M = 15$) | $P$ [nm] | Grating height [nm] | Organic above / below [nm] | Time [min] |
| --- | --- | --- | --- | --- | --- | --- | --- | --- | --- |
| 1 | −0.025 | 0.164 | 0.241 | 0.059 | 0.104 | 1180 | 265.2 | 84.8 / 355.3 | 50.2 |
| 2 | −0.079 | −0.003 | 0.154 | 0.121 | −0.020 | 694 | 278.6 | 254.1 / 60.2 | 22.6 |
| 3 | −0.032 | 0.084 | 0.197 | 0.086 | 0.066 | 1149 | 254.4 | 33.6 / 231.3 | 44.4 |
| 4 | −0.020 | 0.054 | 0.142 | 0.068 | 0.056 | 751 | 294.0 | 267.6 / 147.5 | 18.2 |
| 5 | −0.047 | 0.108 | 0.195 | 0.067 | 0.093 | 745 | 279.8 | 198.0 / 175.6 | 18.9 |
| 6 | −0.032 | 0.070 | 0.155 | 0.066 | 0.064 | 785 | 166.8 | 246.1 / 166.8 | 21.5 |
| 7 | 0.039 | 0.159 | 0.232 | 0.056 | 0.137 | 1130 | 270.7 | 66.2 / 95.1 | 42.8 |
| 8 | 0.007 | 0.046 | 0.183 | 0.105 | 0.020 | 969 | 317.1 | 268.2 / 60.2 | 34.3 |
| 9 | −0.065 | 0.034 | 0.185 | 0.116 | −0.006 | 820 | 249.2 | 26.6 / 253.3 | 29.8 |
| 10 | −0.065 | 0.129 | 0.209 | 0.062 | 0.111 | 1032 | 294.6 | 86.9 / 351.9 | 40.3 |
| 11 | −0.015 | 0.040 | 0.178 | 0.106 | −0.006 | 798 | 282.6 | 241.4 / 28.4 | 25.4 |

## S8. Comparison with a Sequential Design Procedure

In the sequential procedure compared in Section 3.4, the planar cavity was optimized first and fixed, and only the metagrating was then optimized. In the first step, the organic-layer thicknesses of the planar device were optimized for maximum total LEE, resulting in 35 nm above and 18 nm below the emission zone (the first-order cavity resonance). In the second step, only the metagrating was optimized with a stand-alone RCWA model consisting of the metagrating between air on both sides, illuminated with the angular distribution of the emission from the fixed planar cavity. The FoM, the optimizer settings, and the 11 random initial gratings were the same as in the co-design. All final structures were optimized with $M = 10$ and evaluated with the full DMM under the same conditions as Figure 5 (lossless, $\lambda = 650$ nm, $M = 15$, resolution 80).

We tested four versions of the sequential procedure. The first three differ in the second step: the metagrating is illuminated at each angle with the weight of the source distribution (main comparison, Figure 6), illuminated at normal incidence only, or modeled with the organic layer and the 12 nm Ag electrode on its source side, the version most favorable to the sequential procedure. The fourth version repeats the main comparison with the cavity set to the second-order resonance (48 nm above and 248 nm below the emission zone). Table S5 summarizes the results, and Figure S6a and b show the FoM, $T$, and $U$ of all final structures. The co-designed structure had a higher FoM than the main version for 10 of the 11 initial gratings, than the normal-incidence and source-side versions for 8 each, and than the second-order-cavity version for all 11. In Figure 6c, $T$ ranges over 0.129–0.209 for the co-design, 0.139–0.188 for the main version, and 0.109–0.184 for the cavity-fixed procedure, and $U$ over 0.056–0.121, 0.116–0.165, and 0.102–0.151, respectively. When the co-design, the main version, and the cavity-fixed procedure were evaluated again with $M = 20$, the FoM changed by at most 0.019 and the co-design remained higher for the same initial gratings.

For the same final structures, Figure S6c compares the FoM predicted by the stand-alone (SA) metagrating model in the second step with the FoM from the full DMM. The two use the same source and the same normalization to the total dipole power; the SA model treats the emission of the fixed planar cavity as a single pass through the isolated metagrating. In the main comparison, the SA model predicted $T$ = 0.115–0.157, $U$ = 0.060–0.157, and FoM values of −0.047 to 0.049, positive for 6 of the 11 structures. The full DMM gave a higher $U$ for 10 of the 11 structures and a lower FoM for 8. For the source-side version and the second-order cavity, the full DMM gave a higher $U$ and a lower FoM for 9 of the 11 structures each. In all three versions, the vertical offset from the $y = x$ line, $\Delta$FoM = FoM(full DMM) − FoM(SA), decreased with the predicted FoM (slopes −0.47, −0.57, and −0.71; −0.53 with $r = -0.78$ for all 33 structures), and all 20 structures with a positive predicted FoM had a lower FoM in the full DMM. The normal-incidence version is not included in Figure S6c, because its SA prediction is a normal-incidence transmission and cannot be compared with the DMM in magnitude; it predicted $T/U$ = 3.4–110, whereas the full DMM gave $T/U$ = 1.02–1.43.

The final organic-layer thicknesses of the co-designed structures ranged from 26.6 to 268.2 nm above and from 28.4 to 355.3 nm below the emission zone (Table S4), whereas the sequential procedure fixes them at 35 and 18 nm. Because the co-design also started from random thicknesses (Section S7), this spread does not by itself show how the optimum thickness depends on the metagrating.

In the cavity-fixed procedure (Figure 6), the cavity was kept at the same planar optimum, and only the metagrating was optimized with the full DMM, with the same settings and initial gratings as the co-design. It reached FoM values of up to 0.041, with a mean of −0.002 and positive values for 6 of the 11 structures, lower than the co-design from the same initial grating for 9 of the 11.

**Table S5.** FoM ($T - 1.3U$) of the co-design, the four versions of the sequential procedure, and the cavity-fixed procedure for the 11 initial gratings, evaluated with the full DMM under the conditions of Figure 6 ($M = 15$). The last column gives the number of initial gratings for which the co-design reached a higher FoM.

| Procedure | Best | Mean of 11 | Co-design higher |
| --- | --- | --- | --- |
| Co-design (this work) | 0.137 | 0.056 | — |
| Sequential, source-weighted illumination | 0.025 | −0.011 | 10/11 |
| Sequential, normal incidence | 0.016 | −0.007 | 8/11 |
| Sequential, Ag on the source side | 0.028 | −0.005 | 8/11 |
| Sequential, second-order cavity | −0.001 | −0.036 | 11/11 |
| Cavity fixed, metagrating optimized with the DMM | 0.041 | −0.002 | 9/11 |

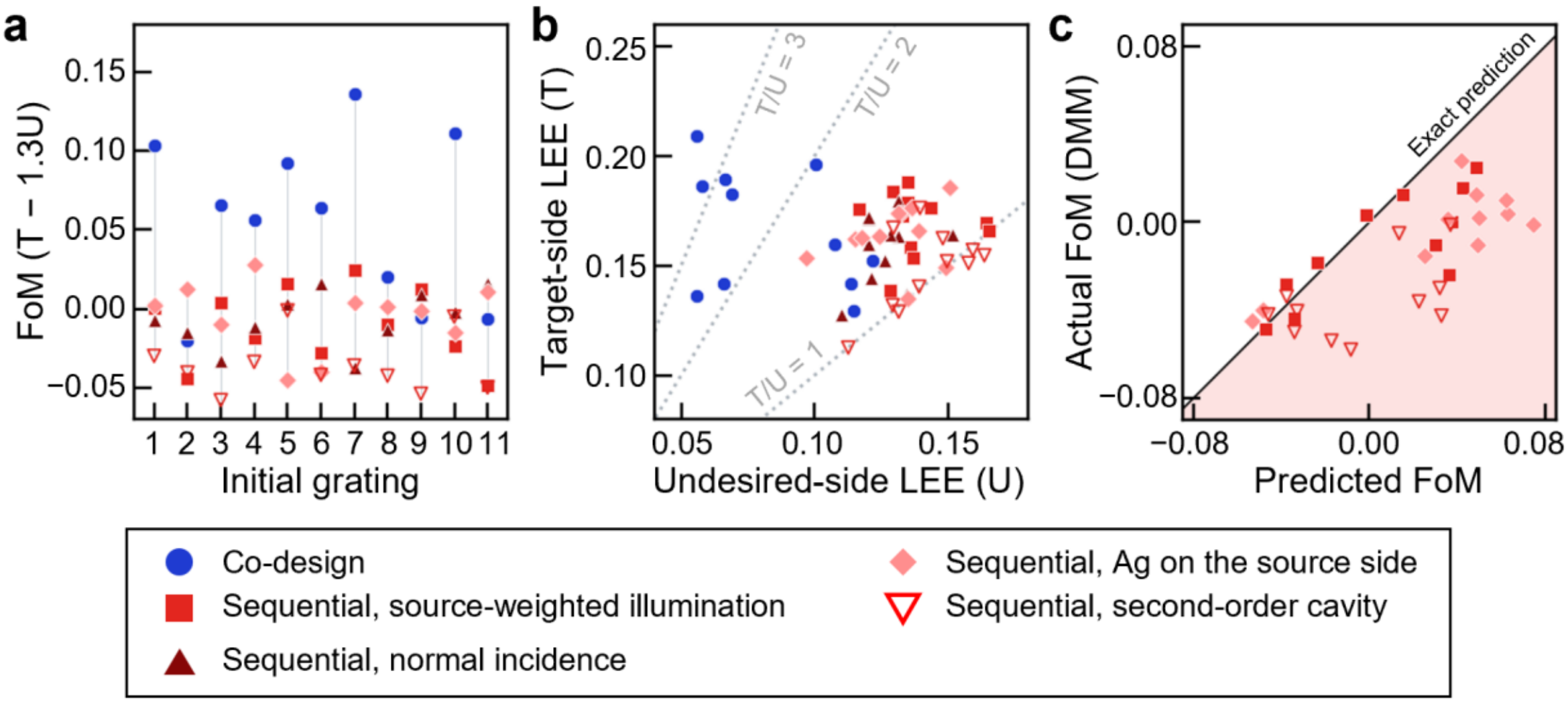

**Figure S6.** Comparison of the co-design with the four versions of the sequential procedure for the 11 initial gratings. All final structures are evaluated with the full DMM without loss at $\lambda = 650$ nm with $M = 15$ and resolution 80. The legend entries correspond to the procedures in Table S5; the source-weighted version is the sequential procedure in Figure 6. a) FoM = $T - 1.3U$ of the final structure for each initial grating; gray lines connect results from the same initial grating. b) $T$ versus $U$ of the final structures. Dotted lines, constant $T/U = 1$, 2, and 3; FoM = 0 corresponds to $T/U = 1.3$. c) FoM calculated with the full DMM versus the FoM predicted by the stand-alone (SA) metagrating model used in the second step of the sequential procedure, for all versions except normal incidence. Solid line, $y = x$; shaded, FoM overestimated by the SA model.

## S9. Convergence with the Number of Diffraction Orders

Figure S7 shows how the results of the two designs depend on the number of diffraction orders $M$. For the corrugated device in Figure 4, $LEE_{15°}$ calculated with $M = 10$, as in Figure 4, differs by 0.23% from that with $M = 20$, and all values for $M \geq 10$ lie within 0.26% of it. The multi-pillar GaP device in Figure 5 has a longer period (1180 nm) and narrower pillars (down to 64 nm) and needs a larger $M$. Its $T$ and $U$ fluctuate for $M < 20$ and decrease slowly for larger $M$; for $M \geq 23$, the FoM changes by at most 0.4% per added order. Compared with $M = 30$, the values in Figure 5 ($M = 15$) are 2.5% lower in $T$ and 10% higher in $U$, so that the FoM is 11% lower, whereas the FoM at $M = 10$, used during the optimization, is 41% higher. FDTD, which does not truncate the diffraction orders, also gives a higher target-side than undesired-side LEE for single $x$-, $y$-, and $z$-oriented dipoles in this device (Section S4, Figure S2b); the far-field patterns of FDTD and the DMM correlate with $r = 0.90$, 0.77, and 0.91 for the $x$-, $y$-, and $z$-oriented dipoles.

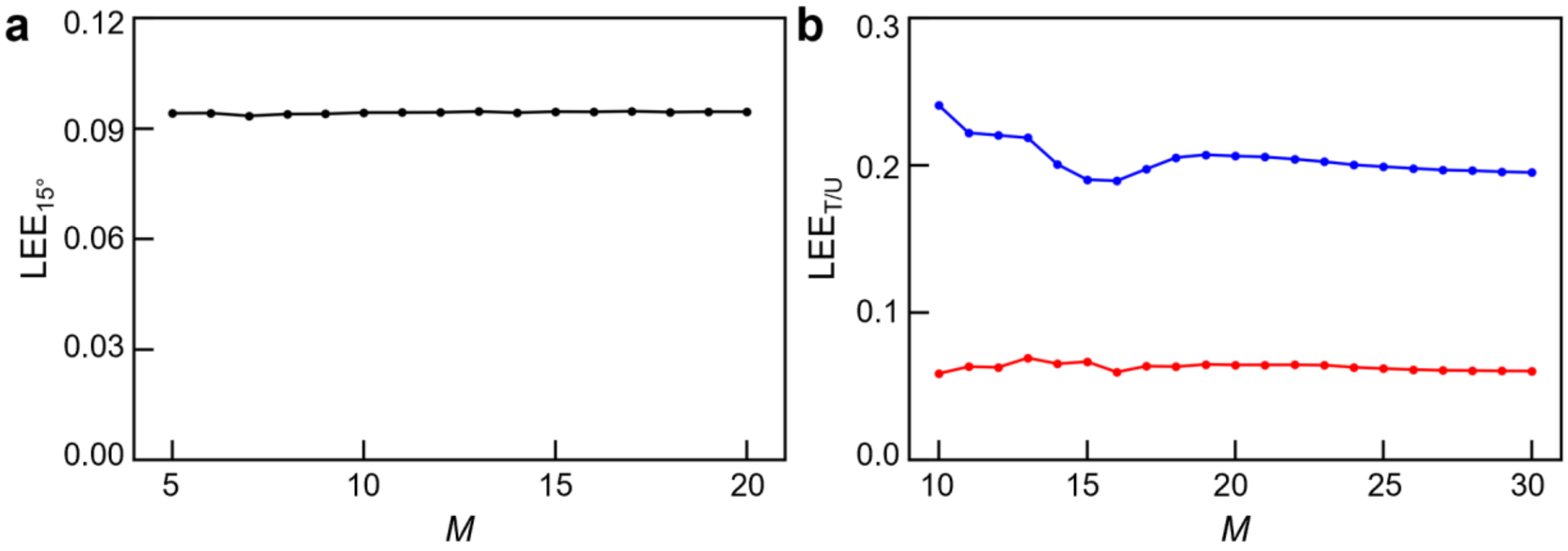

**Figure S7.** Convergence with the number of diffraction orders $M$, calculated without loss with resolution 100. a) $LEE_{15°}$ of the corrugated device in Figure 4 at 530 nm for $M = 5–20$; Figure 4 uses $M = 10$. b) $T$ (blue) and $U$ (red) of the multi-pillar GaP device in Figure 5 at 650 nm for $M = 10–30$; Figure 5 uses $M = 15$, and the optimization used $M = 10$.

## S10. Memory of the Two-Stage Calculation

Table S6 lists the time and memory of the LEE and gradient calculations. The two-stage path reaches a peak of 26.7 GB even without the gradient, because in the post-processing stage each worker holds buffers of the size of the whole wavevector grid; its median memory is 10.8 GB. The forward bar in Figure 2d therefore uses a forward-only path in which this post-processing runs once in the main process. Its peak memory is lower than that of the original DMM, mainly because an idle Python worker uses less memory than an idle MATLAB worker.

Table S6 also compares three ways of computing the same four-variable gradient. Recording the whole calculation as a single graph requires 213.9 GB in one process. In the grouped backward calculation, one process divides the wavevectors into groups, builds and releases the graph of one group at a time, and accumulates the derivatives; this reduces the peak memory to 13.2 GB but takes 928.6 s. The two-stage calculation also holds the graph of only one group per worker (at most 1.66 GB) and runs the groups on 61 parallel workers, which reduces the time to 75.0 s. Its total computation over all workers (about 4,100 core·s) is larger than that of the grouped backward calculation, because the second stage solves RCWA again; the shorter time therefore comes from the parallel execution.

**Table S6.** Time and memory of the LEE and gradient calculations (structure of Park et al., planar emission, $M = 20$, resolution 40, 2 × Xeon Gold 5220).

| Calculation | Method | Processes | Time (s) | Peak[a] (GB) | Idle (GB) | Computation (GB) | Max. per worker (GB) |
| --- | --- | --- | --- | --- | --- | --- | --- |
| Forward | original DMM | 36 workers | 194[d] | 33.5 | 28.6 | 4.9 | |
| Forward | forward-only path | 36 workers | 28.0[f] | 11.12 | 8.28 | 2.84 | |
| Forward | two-stage path, no gradient | 36 workers | 27.2 | 26.72 | 7.73 | 18.99 | |
| Gradient (2 variables) | two-stage | 36 workers | 31.6 | 33.69 | 7.73 | 25.96 | |
| Gradient (all variables) | two-stage | 36 workers | 86.2 | 40.19 | 7.73 | 32.46 | |
| Gradient (all variables) | two-stage | 61 workers | 72.9 | 52.0 | 12.97 | 39.03 | |
| Gradient (4 variables)[c] | two-stage | 61 workers | 75.0 | —[e] | — | — | 1.66[b] |
| Gradient (4 variables)[c] | grouped backward | 1 process, 18 threads | 928.6 | 13.2 | | | |

| Calculation | Method | Processes | Time (s) | Peak[a] (GB) | Idle (GB) | Computation (GB) | Max. per worker (GB) |
| --- | --- | --- | --- | --- | --- | --- | --- |
| Gradient (4 variables)[c] | single graph | 1 process, 9 threads | 691.6 | 213.9 | | | |

[a] Peak memory is the maximum of the summed working sets of all processes; the idle memory is measured after the worker pool starts. Each worker runs a single thread. [b] Largest peak of a single worker. [c] Grating period, height, duty cycle, and organic-layer thickness, with the emitter position fixed relative to the grating. [d] Re-measured on the same workstation during the memory measurement; Figure 2c uses the value reported by Park et al. (186 s).[1] [e] Not measured as the summed working set in this run; only the largest single-worker peak is available. [f] Measured with the memory sampler running; Figure 2c uses 26.1 s, measured without it (mean of three runs). 2 variables: organic-layer thickness and emitter position; all variables: in addition, grating period, height, and duty cycle.

# S11. Optimization and Evaluation Settings

**Table S7.** Settings of the optimizations and evaluations in Sections 3.2–3.4. All optimizations use the Adam optimizer[6] for 50 iterations at a single wavelength, with absorption added to the organic layers during optimization (Section 2.3); all reported values are evaluated without loss. The upper bound of $|u|$ limits the sampled in-plane wavevectors; within this bound, the grid is truncated to whole multiples of the grating vector. The directional design is optimized at resolution 30 because its longer period gives a smaller grating vector ($G = 0.367$ versus 0.892 in units of $n_{\mathrm{org}}k_0$), so that the sampling interval in $u$, $G$/res, is similar to that of the forward design at resolution 80.

| Setting | Forward design (Figures 3c and 4) | Directional design (Figure 5) |
| --- | --- | --- |
| Design variables | Organic-layer thicknesses, $P$, grating height, one duty cycle (one pillar per period) | Organic-layer thicknesses, $P$, grating height, left and right edges of five pillars ($N_{\mathrm{C}} = 10$) |
| FoM | $\mathrm{LEE}_{15°}$ at 530 nm | $\mathrm{LEE}_{\mathrm{target}} - w\ \mathrm{LEE}_{\mathrm{undesired}}$ at 650 nm, $w = 0.1 \rightarrow 1.3$ |
| Adam learning rate | ≈5 nm (thicknesses, grating height, $P$), ≈0.05 ($D$), estimated from the first update | 8 nm (thicknesses, grating height), 15 nm ($P$), 0.05 ($D$) |
| Adam $(\beta_1, \beta_2)$, $\varepsilon$ | (0.9, 0.99), $10^{-8}$ | (0.9, 0.99), $10^{-8}$ |
| Variable scaling | None (physical units, one learning rate per group); $D$ clipped to [0, 1], $P$ rounded to integer nm | Same |
| Aspect-ratio penalty | None | Each pillar and gap width zero or ≥ 0.2 × grating height; weight increased geometrically from 0.1 to 10 from the first iteration |
| Projection | None | Nearest feasible $\mathbf{D}$ from the 11th iteration onward; a pillar whose width reaches zero is removed |
| Absorption, lossless region | $\mathrm{Im}\{\varepsilon\} = 0.02$, 60 nm on each side of the emitter | Same |
| $M$, resolution (optimization) | 10, 80 | 10, 30 |
| $M$, resolution (evaluation) | Figure 3a,b: 10, 80; Figure 3c: 10, 120; Figure 4a,b,d: 10, 150; Figure 4c,e: 10, 200 | 15, 80; Figure S2b: 20, 100 |
| Upper bound of $\lvert u \rvert$ | Optimization: 2.0; Figure 3a,b: 2.0; Figure 3c: 2.0; Figure 4a,b,d: 2.0; Figure 4c,e: 3.5 | Optimization: 2.0; evaluation: 2.34 |
| FDTD (Figure S2) | Three-dimensional; $x$-, $y$-, and $z$-oriented dipoles at the pillar center ($x = 198$ nm) | Same; dipoles at $x = P/2 = 590$ nm |
| FDTD domain, boundaries | 20 × 20 µm; PML except a metal boundary in the Ag substrate | Same |
| FDTD mesh | Automatic non-uniform; 5 nm at the pillar walls; 1 nm ($x$ dipole) or 2 nm ($y$, $z$) at the dipole and in the Ag films | Same |